\documentclass[runningheads]{llncs}

\usepackage[T1]{fontenc}
\usepackage{microtype}
\usepackage{amsmath,amssymb,stmaryrd}
\usepackage{booktabs}
\usepackage{array}
\usepackage{xcolor}
\usepackage{graphicx}
\usepackage{tikz}
\usetikzlibrary{arrows.meta,positioning,fit,backgrounds}
\usepackage{listings}
\usepackage{marvosym}
\usepackage{hyperref}

\hypersetup{colorlinks=true,linkcolor=blue!60!black,citecolor=blue!60!black,urlcolor=blue!60!black}

\newcommand{\dgptype}{\textsf{dgptype}}
\newcommand{\certified}{\textsc{Certified}}
\newcommand{\unknown}{\textsc{Unknown}}
\newcommand{\refuted}{\textsc{Refuted}}
\newcommand{\invalid}{\textsc{Invalid}}
\newcommand{\R}{\mathbb{R}}
\newcommand{\E}{\mathbb{E}}
\newcommand{\Cov}{\operatorname{Cov}}
\newcommand{\Var}{\operatorname{Var}}
\newcommand{\ids}{\operatorname{ids}}
\newcommand{\supp}{\operatorname{supp}}
\newcommand{\lean}[1]{\texttt{#1}}
\newcommand{\irule}[3]{\dfrac{#1}{#2}\;\textsc{\scriptsize(#3)}}
\begin{document}

\title{DGPType: A Lean-Verified Assumption Checker for Statistical Data-Generating Processes}
\titlerunning{DGPType: A Lean-Verified Assumption Checker for Statistical DGPs}
\author{Lei Yang\textsuperscript{(\Letter)} \and Fei Jiang \and Tianyu Ding \and Yi Wang}
\authorrunning{L. Yang et al.}
\institute{Independent Researchers \\ \email{yangleicq@gmail.com}}

\maketitle

\begin{abstract}
The guarantees of a statistical procedure hold only under assumptions on the data-generating process (DGP): finite moments, overlap of propensity scores, independent clusters, or a well-defined target parameter. Simulation studies routinely compose DGPs whose assumptions nobody checks. We present \dgptype{}, a static checker for compositional DGPs written in Python as abstract syntax trees. Given a DGP and a \emph{contract}, a checker written in Lean~4 and compiled to a native binary returns \certified{}, \refuted{}, \unknown{}, or \invalid{} for a malformed AST. \emph{Assumption contracts} state what a method's theorem requires of the DGP: support and overlap, moment and tail bounds, (conditional) independence, exchangeability and cluster structure, distributional laws, and regularity conditions. \emph{Target contracts} state which population quantity an estimator aims at: a regression coefficient vector, an average treatment effect, or a policy value. We prove in Lean, against a measure-theoretic semantics built in Mathlib, that \certified{} implies the contract and \refuted{} implies its negation; the theorems assume only the verdict and depend only on Lean's standard axioms. For eight row designs, we also compile finite sampling plans and prove in Lean that their ideal execution preserves the joint law of all rows. On a 390-specification benchmark, the checker decides 281 of the 354 well-formed queries, answers \unknown{} on the other 73, rejects all 36 malformed inputs, and makes no unsound verdict. A sound per-primitive baseline certifies 26 of the 194 valid specifications, against 165 for \dgptype{}; an unsound one makes 40 wrong verdicts. This benchmark guided the rules. On 103 further specifications that the rules had not seen, an earlier release decided 49, none of them wrongly. On eleven simulation designs from ten published papers (20 checks, including unconfoundedness, missingness at random and exogeneity), it certifies 15 and refutes 5, with no unsound verdict. We also encode two designs from public software, a Cox design whose hazards need not be proportional and a regression whose declared effect is not identified; the checker flags both.
Code: \url{https://github.com/yangleicq/dgptype}.
\end{abstract}

\section{Introduction}
\label{sec:intro}

A statistical method comes with a theorem, and the theorem comes with assumptions about the data-generating process (DGP). Guarantees for inverse-propensity weighting (IPW) commonly assume that the propensity scores $e(X)$, the probabilities of treatment given the covariates $X$, are bounded away from 0 and 1 (\emph{overlap})~\cite{crump2009overlap,khan2010irregular}. For cluster-robust standard errors, which allow arbitrary correlation within a cluster (a group of observations, such as the students of one school), common sufficient conditions include independent clusters and finite fourth moments~\cite{cameron2015cluster}. A coverage claim for a regression slope needs the slope to be the quantity the simulation actually targets. Simulation studies are the standard way to evaluate such methods~\cite{morris2019simulation}, and the DGPs they use are written in NumPy, R or a probabilistic programming language, where the assumptions survive only as comments. When an assumption silently fails, the study can blame the method: \S\ref{sec:overview} shows a coverage study that would report 62\% coverage for a 95\% interval that works as intended.

Three examples show why these assumptions resist ad hoc checking.

\emph{Composition breaks local reasoning.} A standard normal covariate $X$ and the logistic link $\sigma(t)=1/(1+e^{-t})$ are both unobjectionable, but the propensity $\sigma(X)$ violates every overlap bound $[\eta,1-\eta]$ with $\eta>0$, because $X$ is unbounded. Replace $X$ by a normal truncated to $[-2,2]$ and $\sigma(X)\in[0.119,0.881]$ holds almost surely. A checker must propagate supports through the expression.

\emph{Exchangeability is not independence.} Write a clustered dataset as rows $X_{gj}$, row $j$ of cluster $g$. Draw one fair coin $B$ and set every $X_{gj}=B$. The rows are exchangeable---every permutation of the rows leaves their joint law unchanged---yet the clusters are perfectly dependent: $\Pr(X_{11}=X_{21}=1)=1/2\neq 1/4$. Conversely, clusters drawn independently from different laws are independent but not exchangeable. Exchangeability and cluster independence are incomparable, so a checker cannot collapse dependence into a single linear scale from i.i.d.\ downward.

\emph{Moments depend on dependence.} A Student-$t_\nu$ variable lies in $L^p$, i.e.\ has a finite $p$-th absolute moment, exactly for $p<\nu$, so a single integer moment order cannot capture the open interval $p<3$ of $t_3$, and a Gaussian is in every $L^p$ but not in $L^\infty$ (bounded variables). For $X,Y\sim t_5$, the product $XY$ is in $L^4$ when $X$ and $Y$ are independent and not when $Y=X$. No finite sample can detect the absence of a moment, so testing cannot replace reasoning.

Interactive theorem provers can state all of this---Lean's mathematical library Mathlib~\cite{mathlib2020lean} has measure-theoretic probability, $L^p$ spaces and independence---but asking a statistician to prove measurability and integrability for every simulation is impractical, and Mathlib's measures are not executable.

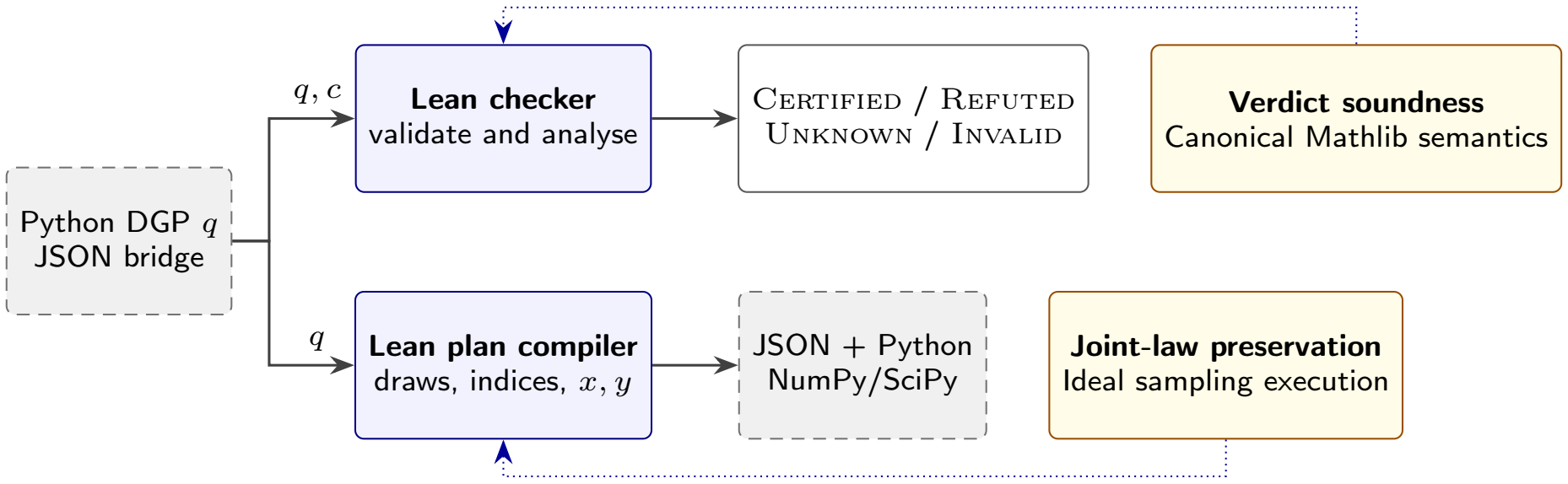
\begin{figure}[t]
\centering
\resizebox{\linewidth}{!}{%
\begin{tikzpicture}[
  font=\sffamily\scriptsize,
  node distance=5mm and 5mm,
  box/.style={draw=black!65, rounded corners=2pt, align=center, inner sep=3pt, minimum height=12mm},
  verified/.style={box, fill=blue!5, draw=blue!50!black},
  proof/.style={box, fill=yellow!10, draw=orange!60!black},
  trusted/.style={box, fill=black!6, draw=black!55, densely dashed},
  arr/.style={-{Stealth[length=2mm]}, semithick, draw=black!75},
  proofarr/.style={-{Stealth[length=2mm]}, densely dotted, draw=blue!60!black}
]
  \node[trusted] (input) {Python DGP $q$\\JSON bridge};
  \node[verified, right=10mm of input, yshift=10mm] (check) {\textbf{Lean checker}\\validate and analyse};
  \node[verified, below=8mm of check] (plan) {\textbf{Lean plan compiler}\\draws, indices, $x,y$};
  \node[box, right=7mm of check] (verdict) {\certified{} / \refuted{}\\\unknown{} / \invalid{}};
  \node[trusted, right=7mm of plan] (exec) {JSON + Python\\NumPy/SciPy};
  \node[proof, right=of verdict] (sound) {\textbf{Verdict soundness}\\Canonical Mathlib semantics};
  \node[proof, right=of exec] (joint) {\textbf{Joint-law preservation}\\Ideal sampling execution};
  \draw[arr] (input.east) -- ++(3mm,0) |- node[pos=.78,above] {$q,c$} (check.west);
  \draw[arr] (input.east) -- ++(3mm,0) |- node[pos=.78,above] {$q$} (plan.west);
  \draw[arr] (check) -- (verdict);
  \draw[arr] (plan) -- (exec);
  \draw[proofarr] (sound.north) -- ++(0,3mm) -| (check.north);
  \draw[proofarr] (joint.south) -- ++(0,-3mm) -| (plan.south);
\end{tikzpicture}%
}
\caption{Two uses of one DGP. Checking takes a contract $c$; sampling a supported row design needs only $q$. A caller can gate sampling on \certified{} (\S\ref{sec:impl}), though the sampling API does not enforce it. Dotted arrows link each proof (yellow) to the Lean function it covers (blue). Both proofs use only Lean's three standard axioms. Dashed boxes are trusted, including numerical execution of the plan. Drawn with the help of the AI systems named in \S\ref{sec:impl}.}
\label{fig:arch}
\end{figure}

\paragraph{Approach.} \dgptype{} separates a one-time proof from a proof-free runtime (Figure~\ref{fig:arch}). Users build a DGP in Python as an abstract syntax tree (AST). Its leaves are primitive random draws such as \lean{Draw("x", Normal(0, 1))}; its inner nodes are operations (\lean{Add}, \lean{Mul}, \lean{Exp}, \ldots) and \emph{designs}, which fix how draws are shared across rows and clusters (\lean{ClusterLinear}, \ldots). Users then ask whether the DGP satisfies a \emph{contract}. An \emph{assumption contract} states what a method's theorem requires of the DGP, such as overlap, $x\in L^4$ or independent clusters. A \emph{target contract} states which population quantity an estimator aims at, such as the ordinary-least-squares (OLS) slope or the average treatment effect. Both are predicates on the law of the DGP. A checker written in Lean~4~\cite{demoura2021lean4} and compiled to a native binary validates the AST, rejecting malformed ones as \invalid{}, and answers \certified{}, \refuted{} or \unknown{}. We prove once, in Lean, that \certified{} implies the contract and \refuted{} implies its negation under a mathematical semantics defined in Mathlib. When neither conclusion follows from the rules, the checker answers \unknown{}.

Certification is useful only if the simulation samples the law that was checked. Drawing a cluster effect afresh for every row, for example, preserves each row's distribution but destroys the dependence within clusters. For eight row designs, \dgptype{} compiles a finite sampling plan from the same Lean definition used in the soundness proof. We prove that ideal execution of this plan preserves the joint law of the model observables $(x,y)$ across all rows. The JSON bridge and the numerical execution of the plan remain trusted and are tested separately (\S\ref{sec:trust}).

To our knowledge, \dgptype{} is the first executable checker with a machine-checked soundness proof that automatically certifies or refutes statistical assumptions about compositional data-generating processes used in simulation studies. For example, it can certify that a proposed clustered regression has the claimed population OLS slope and finite fourth moments, without a user-written proof (Listing~\ref{lst:regression}).

\paragraph{Key ideas.} Four ideas make a verified checker for this domain possible. First, shared randomness is explicit: each draw carries an ID, so disjoint ID sets are a sufficient condition for independence that can be read off the AST, and every analysis can see when two expressions share a draw. Second, dependence structure is not a single scale: exchangeability, cluster independence and conditional independence are separate judgments with separate rules and proofs, and conditional independence is certified by replacing the conditioning expressions with \emph{holes}, placeholders for their values, and comparing the draws that remain. Third, the semantics is one infinite product measure with a coordinate per (ID, law) pair, so every AST has a meaning, independence of disjoint draws is a Mathlib fact, and the main theorems need no side condition beyond the verdict. Fourth, natural definitions of statistical contracts can be subtly wrong in a proof assistant, for instance because Mathlib gives non-integrable integrals and covariances a default value; three contract definitions had to be repaired before their laws became true (\S\ref{sec:sound}).

\paragraph{Contributions.}
\begin{itemize}
\item An assumption language for statistical DGPs and a checker with six interacting analyses (\S\ref{sec:lang}): supports, with exact rational enclosures of $\sigma$, $\tanh$ and $\exp$, for overlap; $L^p$ and $L^\infty$ moments that use independence for products; exact means, covariances and least-squares coefficients of polynomials in the draws; exchangeability and cluster independence as \emph{orthogonal} facts; conditional independence, mean independence and dependence, covering unconfoundedness, missingness at random, instruments and non-informative censoring; and distributional and target contracts, from Gaussianity and the positive regression dependence on a subset (PRDS) of $p$-values to average treatment effects, policy values and the coefficient vectors of least-squares, median, Huber and generalized linear regressions.
\item A Lean~4 mechanization of the executable checker: proofs that \certified{} and \refuted{} are correct for any semantics satisfying an interface of probabilistic laws, and a concrete Mathlib model of that interface on infinite product measures; the resulting theorems assume only the verdict and use only Lean's three standard axioms (\S\ref{sec:sound}).
\item A sampling compiler for row designs with a Lean proof that its plans preserve the joint law of all rows under ideal execution (\S\ref{sec:sampling}), and a Python library that executes the plans numerically.
\item An evaluation on a labelled benchmark against two local baselines, on a second benchmark that the rules of an earlier release had not seen, with ablations, on generated ASTs up to 5\,000 nodes, and on an equation-audited case study of eleven simulation designs from ten published papers (\S\ref{sec:eval}).
\end{itemize}

\section{Overview}
\label{sec:overview}

Listing~\ref{lst:overview} shows the Python interface on the three examples above. A \lean{Draw(id, d)} is a primitive random variable; equal IDs denote the same variable, distinct IDs independent ones. Numeric parameters are exact rationals. \lean{ConstantBroadcast(G, m, d)} is the coin of \S\ref{sec:intro}: $G$ clusters of $m$ rows, all equal to one draw from $d$; \lean{ClusterIndep(k)} asks for at least $k$ clusters, all mutually independent.

\begin{lstlisting}[language=Python,caption={The examples of \S\ref{sec:intro} in \dgptype{}. Verdicts are those returned by the binary.},label={lst:overview},captionpos=b]
from fractions import Fraction as F
from dgptype import *
overlap = HasSupport(F(1, 20), F(19, 20))                       # P(e(X) in [0.05, 0.95]) = 1
x = Draw("x", TruncNormal(0, 1, -2, 2))
check(PropensityModel(x, Logistic(x)), overlap)                 # CERTIFIED
z = Draw("x", Normal(0, 1))
check(PropensityModel(z, Logistic(z)), overlap)                 # REFUTED
coin = ConstantBroadcast(G=40, m=10, dist=Bernoulli(F(1, 2)))
check(coin, RowExchangeable())                                  # CERTIFIED
check(coin, ClusterIndep(2))                                    # REFUTED
a, b = Draw("a", StudentT(5)), Draw("b", StudentT(5))
check(ScalarDGP(Mul(a, b)), InLp(4))                            # CERTIFIED  (independent factors)
check(ScalarDGP(Mul(a, a)), InLp(4))                            # REFUTED    (a^2 in L^4 iff a in L^8)
check(ScalarDGP(Mul(a, Draw("a", Normal(0, 1)))), InLp(2))     # INVALID: one id, two laws
\end{lstlisting}

The checker's answer for the overlap example comes from an interval enclosure: the truncated normal has support $[-2,2]$, and since $\exp(2)\le 3^2$, $\sigma([-2,2])\subseteq[1/(1+9),\,9/10]\subseteq[0.05,0.95]$. For the Gaussian it applies a refutation rule backed by a Mathlib theorem: a law with positive density everywhere puts positive mass on $\{\sigma(X)<\eta\}$.

Listing~\ref{lst:regression} is a typical DGP for studying cluster-robust inference: a clustered regression $y=\beta_0+\beta_1x+u$ with a covariate that has a cluster component, a random intercept and a random slope (cluster-level shifts of the intercept and of the slope), and multiplicative heteroskedasticity, an error scale that depends on $x$, with Student-$t_5$ noise. Draws whose IDs are listed in \lean{cluster\_ids} (here \lean{"a"}, \lean{"u"} and \lean{"v"}) are drawn once per cluster and shared by its rows; all other draws are fresh in every row. \lean{Scale(c,e)} and \lean{SqrtScale(c,e)} denote $c\,e$ and $\sqrt{c}\,e$, and \lean{Conj} is conjunction. The contract asks for at least 40 independent clusters, for $\beta_1$ to be the population OLS slope of $y$ on $x$ in every row, and for $x,u\in L^4$: what cluster-robust inference on $\beta_1$ needs.

\begin{lstlisting}[language=Python,caption={A clustered regression and its contract.},label={lst:regression},captionpos=b]
x   = Add(SqrtScale(F(1, 2), Draw("a", Normal(0, 1))), SqrtScale(F(1, 2), Draw("w", Normal(0, 1))))
eps = SqrtScale(F(3, 5), Draw("e", StudentT(5)))                # unit variance
u   = Add(Scale(F(1, 2), Draw("u", Normal(0, 1))),             # random intercept
      Add(Mul(x, Scale(F(1, 2), Draw("v", Normal(0, 1)))),      # random slope
          Mul(Exp(Scale(F(1, 2), Tanh(x))), eps)))              # heteroskedastic noise
q = ClusterLinear([10] * 40, cluster_ids=["a", "u", "v"], beta0=1, beta1=F(3, 2), x=x, u=u)
check(q, Conj(ClusterIndep(40), Conj(NamedTarget("ols_slope", F(3, 2)), DesignInLp(4))))  # CERTIFIED
\end{lstlisting}

The error $u$ is \emph{not} independent of $x$---its scale depends on $x$, and the random slope multiplies $x$---but each summand is uncorrelated with $x$. This \emph{exogeneity} is what makes $\beta_1$ the population slope: a summand $h\cdot\varepsilon$ whose factor $\varepsilon$ is mean-zero, square-integrable and drawn independently of $x$ and $h$ has $\Cov(x,h\varepsilon)=\E[xh]\E[\varepsilon]-\E[x]\E[h]\E[\varepsilon]=0$.

Exogeneity is easy to break without noticing. Suppose a stress test makes the error skewed by adding $0.1\,w^3$. Because $w$ is also a component of $x$, the error is now correlated with the regressor, and the population slope becomes $3/2+0.3/\sqrt2\approx1.71$. A coverage study that keeps comparing its intervals with the declared $\beta_1=3/2$ finds that nominal 95\% cluster-robust intervals (the CR1 variance estimator, which scales the sandwich by $\frac{G}{G-1}\frac{N-1}{N-2}$ for $G$ clusters and $N$ rows, with $t_{39}$ critical values) cover $3/2$ in only 62.2\% of 2\,000 simulated datasets, and would conclude that cluster-robust inference fails. The intervals did not get worse: they cover the true slope in 92.2\% of the datasets, about as often as in the unmodified design (92.6\%), although both are below the nominal 95\%. The simulation tested the wrong target. \dgptype{} answers \refuted{}: $w^3$ increases with $w$, so the added term is positively correlated with $x$ and the slope lies above $3/2$. The error is found before any data are simulated. With $0.25\,w^3$, coverage of $3/2$ falls to 9.4\%.

\section{The Assumption Language and Checker}
\label{sec:lang}

\subsection{Syntax and validation}

\begin{lstlisting}[caption={Abstract syntax, with the constructor names of the Python library (Lean: \lean{DGPType/Syntax.lean}). All parameters are rationals.},label={lst:syntax},captionpos=b]
Dist     ::= Normal(mu,s) | TruncNormal(mu,s,a,b) | StudentT(nu) | Uniform(a,b) | Bernoulli(p) | Gamma(k)
           | Categorical([q1,...,qK])
Expr     ::= Draw(id,d) | Const(c) | Add(e,e) | Scale(c,e) | SqrtScale(c,e) | Mul(e,e)
           | Logistic(e) | Tanh(e) | Exp(e) | Clip(e,a,b) | Abs(e) | Ncdf(e) | Sin(e)
           | Ind(e,c) | Center(e)
DGP      ::= ScalarDGP(e) | IID(n,e) | Clustered(G,m,lvl,e_c,e_r) | ConstantBroadcast(G,m,d)
           | PropensityModel(e_x,e_p) | LinearClustered(G,m,lvl,b0,b1,e_x,e_u,e_e)
           | ClusterLinear(sizes,cluster_ids,b0,b1,x,u) | PotentialOutcomes(n,e_x,e_p,e_y0,e_y1)
           | TwoSample(n1,n2,e1,e2) | GLM(n,e_x,e_eta,b1) | BanditOPE(n,e_p,e_r)
           | IIDVec(n,[e1,...,ek]) | GaussianPValues(m,mu,blocks,rho) | Bandit(n,q,mu,pi,m)
           | LinearVec(n,[x1,...,xK],b0,[b1,...,bK],u) | GlmVec(n,fam,[x1,...,xK],b0,[b1,...,bK])
           | AR1(n,phi,eps) | SurvivalCox(n,xs,b0,beta,e_c) | MultinomialLogit(n,xs,etas)
           | WeightedCovShift(n,e_x,e_w)
Fam      ::= GlmFamily("binomial_logit") | GlmFamily("poisson_log") | GlmFamily("nb2_log",theta)
Contract ::= HasSupport(lo,hi) | InLp(p) | Bounded | DesignInLp(p) | RowExchangeable
           | ClusterIndep(minG) | NamedTarget(name,v) | Gaussian | JointlyGaussian | EqualLaw
           | EqualScale | Symmetric(c) | NullsUniform | Prds | Overlap(eta) | Component(j,c)
           | NamedCoef(name,j,v) | HuberCoef(k,j,v) | Stationary | IndepCensoring
           | WeightedExchangeable | CondIndep([a,...],[b,...],[c,...]) | MeanIndep(e,[c,...],m)
           | Dependent([a,...],[b,...],[c,...]) | ClusterCondIndep([c,...]) | NonDegenerate
           | Correlated(a,b) | FullRankDesign | SubGaussian(c) | NoAtoms | Lipschitz(e,[x,...],L)
           | Conj(c,c)
\end{lstlisting}

Expressions denote real random variables. \lean{Const(c)} is the constant $c$; \lean{Add}, \lean{Mul}, \lean{Abs}, \lean{Sin}, \lean{Exp} and \lean{Tanh} act pointwise; \lean{Scale(c,e)} is $c\,e$; \lean{Logistic} is $\sigma$ and \lean{Ncdf} the standard normal CDF $\Phi$; \lean{Clip(e,a,b)} is $\min(\max(e,a),b)$, \lean{Ind(e,c)} the indicator $\mathbf 1\{e>c\}$ and \lean{Center(e)} the centred $e-\E[e]$. \lean{SqrtScale(c,e)} denotes $\sqrt{c}\,e$ and lets rational ASTs express irrational standard deviations, such as a unit-variance $t_\nu$ or an intra-cluster correlation $\rho$ via $\sqrt{\rho}\,a_g+\sqrt{1-\rho}\,w$. \lean{Gamma(k)} has shape $k$ and rate 1, and \lean{Categorical([q1,...,qK])} takes the value $i-1$ with probability $q_i$.

A \emph{row design} is a DGP whose observations are rows $(g,j)$, row $j$ of cluster $g$, with observables $(x_{gj},y_{gj})$; an i.i.d.\ design is the case of clusters of size one. A draw ID is read once per dataset (a \emph{global} ID, such as the coin of \lean{ConstantBroadcast}), once per cluster (a \emph{cluster-level} ID, shared by the rows of the cluster), or afresh in every row. The designs fall into five families:
\begin{itemize}
\item \emph{Single observations and i.i.d.\ rows.} \lean{ScalarDGP(e)} is a single observation of $e$, and \lean{IID(n,e)} has $n$ i.i.d.\ rows.
\item \emph{Clustered designs.} \lean{Clustered(\allowbreak G,\allowbreak m,\allowbreak lvl,\allowbreak e\_c,\allowbreak e\_r)} has $G$ clusters of $m$ rows with $x_{gj}=e_c+e_r$, where the draws of $e_c$ are cluster-level. In \lean{ConstantBroadcast(\allowbreak G,\allowbreak m,\allowbreak d)}, of the same shape, every row equals one global draw from $d$. \lean{LinearClustered(\allowbreak G,\allowbreak m,\allowbreak lvl,\allowbreak b0,\allowbreak b1,\allowbreak e\_x,\allowbreak e\_u,\allowbreak e\_e)} is the regression $y=\beta_0+\beta_1x+u+\varepsilon$ with $x=e_x$, a cluster-level random intercept $u=e_u$ and row noise $\varepsilon=e_e$; the level \lean{lvl}, \lean{"cluster"} or \lean{"within\_cluster"}, makes the draws of $e_x$ cluster-level or row-level (in \lean{Clustered} it is a label that does not change the law). \lean{ClusterLinear(\allowbreak sizes,\allowbreak cluster\_ids,\allowbreak b0,\allowbreak b1,\allowbreak x,\allowbreak u)} is the regression $y=\beta_0+\beta_1x+u$ with one cluster per entry of \lean{sizes}; IDs in \lean{cluster\_ids} are cluster-level and all others row-level.
\item \emph{Causal and bandit designs.} \lean{PropensityModel(\allowbreak e\_x,\allowbreak e\_p)} is one unit with covariate $e_x$ and propensity score $e_p$. \lean{PotentialOutcomes(\allowbreak n,\allowbreak e\_x,\allowbreak e\_p,\allowbreak e\_y0,\allowbreak e\_y1)} has $n$ i.i.d.\ units with covariate, propensity score and \emph{potential outcomes} $Y(0)=e_{y0}$ and $Y(1)=e_{y1}$, a unit's outcomes without and with treatment. \lean{BanditOPE(\allowbreak n,\allowbreak e\_p,\allowbreak e\_r)} has $n$ i.i.d.\ rounds with logging propensity $e_p$ and importance-weighted reward $e_r$.
\item \emph{Regression models.} \lean{GLM(\allowbreak n,\allowbreak e\_x,\allowbreak e\_eta,\allowbreak b1)} has $n$ i.i.d.\ rows with covariate $e_x$, linear predictor $\eta=e_\eta$ and declared slope $\beta_1$. \lean{SurvivalCox(\allowbreak n,\allowbreak xs,\allowbreak b0,\allowbreak beta,\allowbreak e\_c)} has $n$ i.i.d.\ subjects with covariates $x$, log-hazard $\eta=\beta_0+\sum_k\beta_kx_k$, event time $T\mid x\sim\mathrm{Exp}(e^{\eta})$ and censoring time $C=e_c$. \lean{MultinomialLogit(\allowbreak n,\allowbreak xs,\allowbreak etas)} has $n$ i.i.d.\ observations whose class probabilities are $\mathrm{softmax}(0,\eta_1,\dots,\eta_{K-1})$.
\item \emph{Other designs.} \lean{TwoSample(\allowbreak n1,\allowbreak n2,\allowbreak e1,\allowbreak e2)} has $n_1$ i.i.d.\ rows from $e_1$ and $n_2$ from $e_2$. \lean{AR1(n,phi,eps)} is the time series $X_t=\phi X_{t-1}+\varepsilon_t$ with i.i.d.\ innovations $\varepsilon_t$. \lean{WeightedCovShift(\allowbreak n,\allowbreak e\_x,\allowbreak e\_w)} has $n$ i.i.d.\ training points from $e_x$ and a test point tilted by the likelihood ratio $w(X)=e_w$.
\end{itemize}
The vector designs \lean{IIDVec}, \lean{LinearVec} and \lean{GlmVec}, and the \lean{GaussianPValues} and \lean{Bandit} designs, are described below. Some designs create \emph{reserved draws}, draws with fixed IDs that the design itself introduces: the coin of \lean{ConstantBroadcast}, the event-time noise of \lean{SurvivalCox}, and the Gaussian and categorical draws of \lean{GaussianPValues} and \lean{Bandit}.

Scalar contracts (\lean{HasSupport}, \lean{InLp}, \lean{Bounded}, and expression-level regularity and distributional contracts) refer to a DGP's \emph{primary expression}: the expression itself for \lean{ScalarDGP} and \lean{IID}, the propensity $e_p$ for \lean{PropensityModel}, \lean{PotentialOutcomes} and \lean{BanditOPE}, the linear predictor $e_\eta$ for \lean{GLM}, the innovation $\varepsilon$ for \lean{AR1}, and the weight $e_w$ for \lean{WeightedCovShift}. \lean{IIDVec(\allowbreak n,\allowbreak [e1,\dots,ek])} has $n$ i.i.d.\ vector rows whose components may share draws, and \lean{Component(j,c)} asks contract \lean{c} of the $j$-th component as an \lean{IID} design. \lean{GaussianPValues(\allowbreak m,\allowbreak mu,\allowbreak blocks,\allowbreak rho)} denotes one vector of $m$ one-sided $p$-values $p_i=1-\Phi(z_i)$, where $z$ is Gaussian with mean \lean{mu}, unit variances and correlation $\rho$ inside consecutive blocks: for $\rho\ge0$, $z_i=\mu_i+\sqrt{\rho}\,f_b+\sqrt{1-\rho}\,\varepsilon_i$ with one shared factor $f_b$ per block $b$; for $\rho<0$, $z$ is built from the eigen-decomposition of each block's equicorrelation matrix. \lean{Bandit(\allowbreak n,\allowbreak q,\allowbreak mu,\allowbreak pi,\allowbreak m)} is a tabular contextual bandit with contexts $C\sim\mathrm{Categorical}(q)$, logging and target policies $\mu(\cdot\mid c)$, $\pi(\cdot\mid c)$, and reward means $m(c,a)$; its \emph{policy value} is the expected reward of $\pi$, which an off-policy estimator recovers from data logged under $\mu$.

\lean{LinearVec} has $n$ i.i.d.\ rows with regressors $x_1,\dots,x_K$ and response $y=\beta_0+\sum_k\beta_kx_k+u$, where $u$ may share draws with the regressors, so heteroskedastic noise $h(x)\,\varepsilon$ is \lean{Mul(h,eps)}. \lean{GlmVec} has $n$ i.i.d.\ rows with linear predictor $\eta=\beta_0+\sum_k\beta_kx_k$ and $y\mid x$ Bernoulli$(\sigma(\eta))$, Poisson$(e^\eta)$, or negative binomial with mean $\mu=e^\eta$ and variance $\mu+\mu^2/\theta$ (NB2), realized as a Poisson--Gamma mixture.

Before any analysis, \lean{check} validates the whole query: the DGP and every expression the contract mentions. Primitives must satisfy their parameter constraints ($s>0$, $a<b$, $\nu>0$, $p\in[0,1]$, $k>0$, categorical weights nonnegative and summing to one), \lean{SqrtScale} needs $c\ge 0$, and \lean{Clip} needs $a\le b$. Sizes must be positive, and policy tables must be probability vectors of matching shape. A $p$-value design needs $m\ge1$, blocks that partition the $m$ coordinates, $-1<\rho<1$, and $1+(b-1)\rho\ge0$ for every block size $b$ (positive semi-definiteness). Regression designs need $K\ge1$ regressors and one coefficient per regressor, and the NB2 dispersion and the threshold $k$ of Huber regression (the residual size beyond which its loss grows linearly rather than quadratically) must be positive. Every occurrence of an ID must declare the same distribution, including the reserved draws. Validation is global so that no rule can mask a malformed subtree it ignores, such as one under \lean{Scale(0,\_)}. Finally, every \lean{Center(e)} needs a finite mean: if $e\notin L^1$ is proved the query is \invalid{}, and if $e\in L^1$ cannot be established it is \unknown{}. Other invalid ASTs return \invalid{}.

Table~\ref{tab:contracts} in Appendix~\ref{app:contracts} gives the meaning of each contract in the semantics of \S\ref{sec:sound}, where $\llbracket e\rrbracket$ is the random variable denoted by $e$.

\subsection{Analyses}

This section explains how the checker reaches a verdict. The checker is a set of interacting functions on a validated AST; the moment rules, for instance, use the draw-disjointness test of the independence analysis. Each follows the structure of the AST, derives a fact about an expression from facts about its parts, and returns a verdict in $\{\certified{},\unknown{},\refuted{}\}$. Conjunctions certify when both conjuncts do and refute when one does. We show the main analyses; Appendix~\ref{app:contracts} covers the remaining contracts. Refutation rules mirror the certification rules shown.

\paragraph{Support and overlap.} Each expression gets an interval with extended-rational endpoints by interval arithmetic for \lean{Add}, \lean{Scale}, \lean{Mul} and \lean{Clip}, and for \lean{SqrtScale} via the rational bound $\sqrt{c}\le\max(1,c)$. Monotone links get rational enclosures from $e^{t}\le 3^{\lceil t\rceil}$ for $t\ge 0$:
\[
\irule{\supp(e)=[a,b],\ a,b\in\mathbb{Q}}{\supp(\lean{Logistic}(e))=[\underline\sigma(a),\overline\sigma(b)]}{Supp-Log}
\qquad
\irule{\supp(e)\subseteq[\mathit{lo},\mathit{hi}]}{e:\lean{HasSupport}(\mathit{lo},\mathit{hi})}{Supp}
\]
with $\underline\sigma(a)=(1+3^{\lceil -a\rceil})^{-1}$ for $a<0$ and $1/2$ otherwise, symmetrically for $\overline\sigma$; $\tanh$ maps into $[-1,1]$ and $\exp$ of a bounded interval into a bounded one. The checker refutes when a primitive's support sticks out of the queried interval. It also refutes $\sigma(e)\in[\mathit{lo},\mathit{hi}]$ with $0<\mathit{lo}$ or $\mathit{hi}<1$ when $e$ has \emph{full support}, i.e.\ charges both tails $(-\infty,-M)$ and $(M,+\infty)$ for every $M$. Full support holds for \lean{Normal} and \lean{StudentT} and propagates through non-zero \lean{Scale}, positive \lean{SqrtScale} and independent \lean{Add}.

These two rules see one draw or one sigmoid at a time. For a composite expression the checker searches for a counterexample. A \emph{box} assigns to each draw a rational interval, or an atom of a discrete law. If every interval has positive probability under its law, the box has positive probability, because the draws are independent; if interval arithmetic on the box places the expression outside $[\mathit{lo},\mathit{hi}]$, the contract is false:
\[
\irule{\forall k.\ \Pr(\xi_k\in B_k)>0\qquad \mathrm{encl}_B(e)\cap[\mathit{lo},\mathit{hi}]=\emptyset}{\neg\;e:\lean{HasSupport}(\mathit{lo},\mathit{hi})}{Supp-Box}
\]
For $U_1,U_2\sim\mathcal U(0,1)$ this refutes $U_1+U_2\in[0,1.9]$. The argument needs no continuity, so it also covers indicators. Candidate boxes come from a deterministic coordinate ascent, which is not trusted: the verdict rests only on the two premises, checked for the box that was found. On a box, $\exp$ and $\sqrt{\cdot}$ have tighter rational bounds than above, for example $(1+x/2^{16})^{2^{16}}\le e^x$ for $x\ge-2^{16}$. The same search refutes \lean{Overlap} for \lean{MultinomialLogit}.

A box refutes one fixed bound, whereas the treatment effect below needs \emph{some} bound $\eta>0$. For this the checker derives \emph{limit points}, numbers that an expression approaches arbitrarily closely with positive probability: $0$ and $1$ for $\sigma(e)$ with full-support $e$, and their images under scaling and independent sums. Thus $0.1+0.9\,\sigma(Z)$ has the limit point 1, so no $\eta>0$ bounds it away from 1.

\paragraph{Moments.} \lean{InLp(p)} is answered for the queried $p\ge1$, and boundedness ($L^\infty$) is a separate judgment, because neither ``highest moment'' nor $L^\infty\Rightarrow L^p$ alone describes Gaussians and Student-$t$ laws:
\begin{gather*}
\irule{1\le p<\nu}{\lean{StudentT}(\nu):L^p}{Lp-T}
\qquad
\irule{e_1:L^p\quad e_2:L^p}{\lean{Add}(e_1,e_2):L^p}{Lp-Add}
\\[4pt]
\irule{e_1:L^\infty\quad e_2:L^p}{\lean{Mul}(e_1,e_2):L^p}{Lp-MulBdd}
\qquad
\irule{e_1:L^{2p}\quad e_2:L^{2p}}{\lean{Mul}(e_1,e_2):L^p}{Lp-H\"older}
\\[4pt]
\irule{\ids(e_1)\cap\ids(e_2)=\emptyset\quad e_1:L^p\quad e_2:L^p}{\lean{Mul}(e_1,e_2):L^p}{Lp-MulInd}
\end{gather*}
Normal, truncated normal, uniform, Bernoulli and Gamma laws are in every $L^p$; $\sigma$, $\tanh$, \lean{Clip} and $\exp$ of a bounded-above expression are bounded; and $\exp(e)$ lies in every finite $L^p$ whenever $e$ has a finite moment-generating function on $\R$ (affine combinations of Gaussian and bounded expressions, certifying lognormal designs). Refutation: $t_\nu\notin L^p$ for $p\ge\nu$, Gaussians, $t$ and Gamma laws are unbounded, non-zero scaling and independent sums ($\ids(e_1)\cap\ids(e_2)=\emptyset$) preserve both $L^p$ and $L^\infty$ failures, self-squares satisfy $e\cdot e\in L^p\iff e\in L^{2p}$, and $\exp(e)$ is unbounded whenever $e$ has full support.

\paragraph{Exact moments.} The rules above combine facts about subexpressions and lose cancellations: they cannot see that $X-X=0$ or that $\Cov(Z+V,Z-V)=0$ for independent $Z,V$ of equal variance. When they return \unknown{}, the checker expands the expression into a normal form $\sum_i c_i\sqrt{r_i}\,\prod_k a_k^{n_{ik}}$ with rational $c_i$, natural $r_i$ and \emph{atoms} $a_k$, which are draws or subexpressions that are not polynomials. Equal terms cancel whatever their atoms are. If all atoms are draws, independence gives
\[
\E\Bigl[\sum_i c_i\sqrt{r_i}\prod_k\xi_k^{n_{ik}}\Bigr]=\sum_i c_i\sqrt{r_i}\prod_k\E\bigl[\xi_k^{n_{ik}}\bigr],
\]
where the checker knows the moments of normal draws up to order 4, of uniform, Bernoulli, categorical and Gamma draws up to order 8, of Student-$t$ draws up to order 2 when they exist, and the mean of truncated normals. Variances and covariances follow, also for expressions that share draws. A value is certified to be zero when its normal form is empty, and to be non-zero when rational bounds on the $\sqrt{r_i}$ exclude zero, so the checker never decides whether square roots are linearly independent over $\mathbb Q$. The results decide claimed means and mean contrasts, \lean{EqualScale} and \lean{Correlated}; they refute \lean{EqualLaw} when means or variances differ, and show that an expression whose draws cancel is constant.

Expansion can be exponential, so a normal form has at most 256 terms and a product at most 1\,024 pairs of terms; beyond these limits the answer stays \unknown{}. The box search is limited in the same way, to 24 draws and a fixed amount of work.

\paragraph{Symmetry and independence.} \lean{RowExchangeable} and \lean{ClusterIndep(minG)} are separate judgments with no implication between them. \lean{IID}, \lean{IIDVec}, \lean{LinearVec}, \lean{Potential\allowbreak Outcomes}, \lean{GLM}, \lean{BanditOPE}, \lean{SurvivalCox} and \lean{MultinomialLogit} designs have both; \lean{TwoSample} designs are cluster-independent for any arms, whose rows read disjoint coordinates, and exchangeable when \lean{EqualLaw} is certified; \lean{Clustered}, \lean{Linear\allowbreak Clustered} and \lean{Cluster\allowbreak Linear} with at least \lean{minG} clusters are cluster-independent by construction of their designs; \lean{Constant\allowbreak Broadcast} is exchangeable and, for $G\ge2$ and a non-degenerate law, \emph{refuted} as cluster-independent. \lean{ClusterIndep(minG)} is also refuted for a design with fewer than \lean{minG} clusters, and \lean{RowExchangeable} for a \lean{TwoSample} design whose \lean{EqualLaw} is refuted: swapping a row of each arm shows that exchangeable arms have equal laws.

\paragraph{Conditional independence.} \lean{CondIndep(as,bs,cs)} states $A\perp B\mid C$ for the vectors $A,B,C$ of the listed expressions. The checker replaces every occurrence of an expression of \lean{cs} inside \lean{as} and \lean{bs} by a \emph{hole} and collects the draws that remain. It certifies when the remaining draws of \lean{as}, those of \lean{bs}, and the draws of \lean{cs} are pairwise disjoint. Conditioning is on the \emph{value} of an expression, not on its draws: with $X=x_1+x_2$, a treatment that depends on $x_1$ alone is not certified independent of an outcome that does too. This one rule covers the causal and missing-data assumptions that are conditional independences: unconfoundedness $W\perp(Y(0),Y(1))\mid X$ of an explicit treatment $W=\mathbf 1\{\sigma(X)>U\}$ whose noise $U$ the outcomes do not share; missingness at random given $X$; an instrument, a variable that moves the treatment but reaches the outcome only through it, here $Z=X+z$ independent of the confounder given $X$; sequential ignorability of a mediator, a variable on the causal path from treatment to outcome that must be unconfounded given the treatment and $X$; and non-informative censoring $C\perp T\mid X$ (\lean{IndepCensoring}), with the event time written $T=E\,e^{-\eta}$ under a reserved draw $E\sim\mathrm{Exp}(1)$. The proof fills the holes with the values of \lean{cs}: then $A=F(C,\omega)$ and $B=G(C,\omega)$, where $F(z,\cdot)$ and $G(z,\cdot)$ read disjoint coordinates that are independent of $C$. Hence $\mathrm{law}(C,A,B)=(\mathrm{id}\times(\kappa_A\times\kappa_B))\circ\mathrm{law}(C)$ with $\kappa_A(z)=\mathrm{law}(F(z,\cdot))$ and $\kappa_B(z)=\mathrm{law}(G(z,\cdot))$. Uniqueness of conditional distributions identifies $\kappa_A$ and $\kappa_B$ with the conditional laws, and Mathlib's characterization of \lean{CondIndepFun} by conditional distributions concludes.

Three rules refute $A\perp B\mid C$. First, suppose the same non-degenerate expression, independent of $C$, is listed in both \lean{as} and \lean{bs}; a shared subexpression is not enough, since $X+Y$ and $X-Y$ are independent for independent standard normal $X,Y$. The listed expression would be conditionally independent of itself; its conditional law is its law, so it would be independent of itself and hence constant. Second, a \emph{covariance witness}. Suppose $a\in$\,\lean{as} and $b\in$\,\lean{bs} split as $a=h_a(C)+x$ and $b=h_b(C)+y$, where $h_a,h_b$ are functions of the values of \lean{cs} and $x=\sum_k\alpha_k\xi_k$, $y=\sum_k\beta_k\xi_k$ are affine in independent draws $\xi_k\in L^2$ that are independent of $C$. Given $C=z$, the laws of $a$ and $b$ are those of $x$ and $y$ shifted by $h_a(z)$ and $h_b(z)$. Under $A\perp B\mid C$ the law of $(C,a,b)$ therefore factors, and removing the shifts gives $\mathrm{law}(x,y)=\mathrm{law}(x)\otimes\mathrm{law}(y)$, hence $\Cov(x,y)=\sum_k\alpha_k\beta_k\Var(\xi_k)=0$. The checker refutes when every $\xi_k$ is non-degenerate and all products $\alpha_k\beta_k$ have one sign, one of them non-zero: every term of the sum then has that sign and one is non-zero. No variance needs to be computed, and the draws need not be Gaussian. Non-degeneracy matters: for $\xi\sim\mathrm{Bernoulli}(0)$ the products can be positive while the covariance vanishes. With $C$ empty, the witness shows that observations sharing a random effect are dependent, although they are independent given it. Third, when the coefficient products have mixed signs or $x$ and $y$ are not affine, the exact covariance of $x$ and $y$ is used instead, if it is known and not zero.

\paragraph{Mean independence.} \lean{MeanIndep(e,cs,m)} states $\E[e\mid C]=m$, the exogeneity condition of regression, which lies between uncorrelatedness and independence. It is derived compositionally: an expression independent of $C$ has $\E[e\mid C]=\E[e]$; a product $h\cdot u$, with $h$ a function of the values of \lean{cs}, $u$ independent of $C$, $\E[u]=0$ and $h,u\in L^1$, has conditional mean $h\,\E[u]=0$; sums and scalings combine; a different derived constant is refuted. Thus $h(x)\,\varepsilon$ is certified mean-independent of $x$, while $x^2-1$, uncorrelated with a standard normal $x$, is not.

\paragraph{Further contracts.} Appendix~\ref{app:contracts} gives the rules for the remaining contracts: dependence, the negation of conditional independence, which states that confounding is present or that observations sharing a random effect are dependent; conditional independence of the rows of a cluster given its random effects; regularity conditions (non-degeneracy, correlation, full rank, sub-Gaussian tails, absence of atoms, Lipschitz constants); distributional laws (Gaussianity, equality in law, symmetry, uniform null $p$-values); positive dependence of $p$-values; and the coefficient vectors of least-squares, median, Huber regression (which bounds the influence of large residuals) and generalized linear models.

\paragraph{Estimands.} \lean{NamedTarget("ols\_slope", v)} states that in every row $\Var(x)\neq0$ and $\Cov(x,y)=v\Var(x)$, i.e.\ $v$ is the population OLS slope. For \lean{ClusterLinear} with $y=\beta_0+\beta_1x+u$ the basic rule certifies $v=\beta_1$ when $x\in L^2$ is non-degenerate and every summand of $u$ passes the exogeneity test of \S\ref{sec:overview}, where $x\perp_{\mathrm{cov}}t$ means $x,t\in L^2$ and $\Cov(x,t)=0$:
\begin{gather*}
\irule{x:L^2\quad \varepsilon:L^2\quad h:L^2\quad \E[\varepsilon]=0\quad \ids(\varepsilon)\cap(\ids(x)\cup\ids(h))=\emptyset}{x\perp_{\mathrm{cov}}h\cdot\varepsilon}{Unc-Het}
\\[4pt]
\irule{x:L^2\quad \Var(x)>0\quad \forall t\in\mathrm{summands}(u).\ x\perp_{\mathrm{cov}}t}{\lean{ClusterLinear}(\ldots,\beta_1,x,u):\lean{NamedTarget}(\text{ols\_slope},\beta_1)}{OLS}
\end{gather*}
A bare summand $\varepsilon$ is the case $h=1$. Mean facts are computed exactly ($\E[\mathrm{Uniform}(a,b)]=(a+b)/2$, $\E[t_\nu]=0$ for $\nu>1$, $\E[\mathrm{Gamma}(k)]=k$, linearity). For \lean{PotentialOutcomes(\allowbreak n,\allowbreak e\_x,\allowbreak e\_p,\allowbreak e\_y0,\allowbreak e\_y1)}, the average treatment effect \lean{NamedTarget(\allowbreak "ate",\allowbreak v)} is the conjunction of (i) uniform overlap of the propensity expression, $\exists\eta>0.\ \Pr(\eta\le e_p\le 1-\eta)=1$, and (ii) $\E[Y(1)-Y(0)]=v$, including additive cancellation $Y(1)=Y(0)+\delta$ when $Y(0)\in L^1$ is nonlinear. Unconfoundedness is the separate contract \lean{CondIndep(\allowbreak [W],\allowbreak [Y0,Y1],\allowbreak [X])} for an explicit treatment $W$. Three further constructors follow the same pattern. \lean{TwoSample(\allowbreak n1,\allowbreak n2,\allowbreak e1,\allowbreak e2)} checks \lean{NamedTarget(\allowbreak "mean\_diff",\allowbreak v)} via $\E[e_1-e_2]=v$. \lean{GLM(\allowbreak n,\allowbreak e\_x,\allowbreak e\_eta,\allowbreak b1)} checks \lean{NamedTarget(\allowbreak "glm\_slope",\allowbreak b1)}: the declared coefficient and a bounded linear predictor $\eta\in L^\infty$, without a score equation (contrast \lean{glm\_coef}, Appendix~\ref{app:contracts}). \lean{BanditOPE(\allowbreak n,\allowbreak e\_p,\allowbreak e\_r)} checks \lean{NamedTarget(\allowbreak "policy\_value",\allowbreak v)} via uniform overlap of the logging propensity $e_p$ and $\E[e_r]=v$. Both overlap conditions are refuted by limit points, in particular for full-support logistic propensities, and both values by a different exact mean. 

An endogenous error shifts the slope to $\beta_1+\Cov(x,u)/\Var(x)$. A claim $v$ is true iff $x,u\in L^2$, $\Var(x)\ne0$ and $\Cov(x,(\beta_1-v)x+u)=0$. If $x$ and $u$ expand, within the size limits above, into polynomials whose moments are known, the checker computes this variance and covariance. It certifies $v$ when the variance is provably non-zero and the normal form of the covariance is empty, refutes $v$ when the covariance is provably non-zero or the variance is zero, and otherwise does not decide by this rule. For example, let $u=x+\varepsilon$ with $\varepsilon$ independent of $x$, both with known second moments and $x$ not constant: then $v=\beta_1+1$ is certified and every other value refuted. For other errors it can often derive the sign of the shift:
\[
\irule{\begin{array}{@{}c@{}}x:L^2\qquad \Var(x)>0\qquad v\le\beta_1\\ \forall t.\ t:L^2\ \text{and}\ \bigl(x\perp_{\mathrm{cov}}t\ \text{or}\ \Cov(x,t)>0\bigr)\qquad \exists t.\ \Cov(x,t)>0\end{array}}{\lean{ClusterLinear}(\ldots,\beta_1,x,u):\neg\,\lean{NamedTarget}(\text{ols\_slope},v)}{OLS-Ref}
\]
where $t$ ranges over the summands of $u$, and symmetrically for $\Cov(x,t)<0$ and $v\ge\beta_1$. It derives $\Cov(x,t)>0$ for $t\in L^2$ that is a strictly increasing function of $x$, or when $t$ and some summands of $x$ are strictly monotone in the same direction in one shared non-degenerate draw and no other summand of $x$ shares a draw with $t$. Strict monotonicity is read off the AST: sums, shifts, non-zero scalings, odd powers, $\exp$, $\sigma$, $\tanh$ and $\Phi$. For $X=f(B)$ and $Y=g(B)$ with $f,g$ strictly increasing and an independent copy $B'$ of $B$,
\[
2\Cov(X,Y)=\E\bigl[(f(B)-f(B'))(g(B)-g(B'))\bigr]>0
\]
unless $B$ is constant, so the proof needs only functions of one variable and no association inequality for product measures. The rule also covers \lean{LinearClustered} with a cluster-level regressor. Values on the side of the shift, and errors whose terms pull in opposite directions, remain \unknown{} unless the exact moments decide them. In the example of \S\ref{sec:overview} they do not, because the error also contains $\exp(\tanh(x)/2)$; the sign rule refutes it.

In the semantics each of these estimands has at most one value, so whenever the checker derives the value, a different claim $v$ is refuted. All target contracts are statements about the population law of the DGP; the behaviour of estimators, such as bias, standard errors and coverage, is what the simulation study then measures.

\section{Semantics and Mechanized Soundness}
\label{sec:sound}

This section makes precise what a \certified{} verdict means---a statement about the probability law of the DGP---and how the proof that the checker is correct is organised: an interface of probabilistic laws (\S\ref{sec:interface}), a concrete model in Mathlib that satisfies it (\S\ref{sec:model}), one rule followed from checker to Mathlib (\S\ref{sec:endtoend}), and what remains trusted (\S\ref{sec:trust}).

\subsection{A semantic interface}
\label{sec:interface}

Soundness is proved in two layers. The first is a Lean structure \lean{ProbSemantics} that packages 38 semantic predicates (26 on expressions, 12 on DGPs) with the 284 laws the checker relies on. Among them are interval laws per constructor, the Minkowski and H\"older inequalities, the independent-product law, independence of draws with disjoint IDs, the covariance identity behind (\textsc{Unc-Het}), the positive probability of a box, the values of exact means and covariances, the probability integral transform, the inverse-propensity-weighting identity for tabular bandits, the rules for conditional expectations, and one law per structural rule.
The laws about single draws are not abstract: a field \lean{draw\_inLp} states that \lean{exprInLp (Draw id d) p} holds iff the Mathlib law \lean{d.law} has a finite $p$-th moment, and so on, so every fact about a primitive distribution is a Mathlib theorem. Among them is \lean{lawInLp\_studentT\_iff}, $t_\nu\in L^p\iff p<\nu$, which we prove from the integrability of $|y|^s(1+y^2/\nu)^{-(\nu+1)/2}$. A contract's meaning is \lean{S.satisfies q c}, defined by cases on the contract. By structural induction over the checker,
\begin{align*}
\lean{check\_sound} &: \lean{check q c = certified} \to \lean{S.satisfies q c}\\
\lean{check\_refute\_sound} &: \lean{check q c = refuted} \to \neg\,\lean{S.satisfies q c}
\end{align*}
for every \lean{S : ProbSemantics}. Both are corollaries of one theorem,
\[
\lean{check\_holds} : \lean{(check q c).Holds (S.satisfies q c)},
\]
where \lean{v.Holds P} is $P$ for \certified{}, $\neg P$ for \refuted{} and trivially true otherwise, so the proof visits each branch of the checker once. On its own, this layer would leave open whether the interface is satisfiable; an inconsistent set of laws would make both theorems vacuous.

\subsection{A concrete model}
\label{sec:model}

The second layer constructs \lean{Model.canonical : ProbSemantics} and proves every law. Expressions are interpreted on $\Omega_E=\R^{\mathit{Key}}$, $\mathit{Key}=\mathit{String}\times\mathit{Dist}$, with the product measure $P_E=\bigotimes_{k}\mathrm{law}(k)$ (\lean{Measure.infinitePi}); a draw reads its coordinate and the other constructors act pointwise. Keying by the pair (ID, law) makes the model defined on every AST, including invalid ones, which are answered \invalid{} and never reach a \certified{} or \refuted{} verdict. Disjoint ID sets read disjoint coordinate blocks, which gives independence and with it the independent-product $L^p$ law and the covariance identity.

DGPs are interpreted on $\Omega_D=\R^{\mathbb{N}\times\mathbb{N}\times\mathit{Key}}$ with coordinates (cluster $g$, slot $s$, key). Each constructor determines a \emph{design}: cluster sizes, global IDs, cluster-level IDs and the row observables $(x,y)$. Row $j$ of cluster $g$ reads key $k$ from slot $(0,0,k)$ if $k$ is global, $(g,0,k)$ if cluster-level and $(g,j{+}1,k)$ otherwise. This reindexing is injective for each row, so every row has law $P_E$ (\lean{map\_env}), which transfers expression-level facts to rows. Exchangeability is invariance of the joint law of all rows under every permutation of the row index type; cluster independence is mutual independence (\lean{iIndepFun}) of the per-cluster row vectors, which holds when the clusters read disjoint coordinates. The counterexample of \S\ref{sec:intro} becomes a theorem: the broadcast coin violates cluster independence for $G\ge2$. Vector rows of \lean{IIDVec} and the rows of the two \lean{TwoSample} arms get their own joint-law and \lean{iIndepFun} statements, and \lean{GaussianPValues} and \lean{Bandit} are interpreted on $P_E$ through generated expressions and reserved draw IDs.

Three definitions needed care. Uncorrelatedness was first stated as ``$u\in L^2$ and $\Cov(x,u)=0$''. The law ``$x\perp u_1$ and $x\perp u_2$ imply $x\perp u_1+u_2$'' is false under that definition: Mathlib gives the covariance of a non-integrable $x$ a conventional ``junk'' value, and a Cauchy $x$ is a counterexample. The final definition requires $x\in L^2$ as well. Second, the OLS target must hold \emph{per row} with $\Var(x)\neq0$ for the identity $\Cov(x,y)=\beta_1\Var(x)$ to determine $\beta_1$; without the variance condition a constant regressor would satisfy every slope. Third, for the same reason, every coefficient contract asserts a \emph{unique} root and, for GLMs, integrability of every score integrand. Otherwise a collinear design would admit several coefficient vectors, and Mathlib's junk value $0$ for non-integrable integrals would make any vector a root.

\begin{theorem}[Concrete soundness]
For every \lean{q : DGP} and \lean{c : Contract}, \lean{check q c = certified} implies \lean{Model.canonical.satisfies q c}, and \lean{check q c = refuted} implies its negation.
\end{theorem}
\noindent The Lean names are \lean{Model.check\_\allowbreak sound\_\allowbreak canonical} and \lean{Model.check\_\allowbreak refute\_\allowbreak sound\_\allowbreak canonical}.

\lean{\#print axioms} on both theorems lists only \lean{propext}, \lean{Classical.choice} and \lean{Quot.sound}, Lean's standard axioms. The development contains no \lean{sorry} or \lean{admit}, which would skip a proof, and no \lean{native\_decide}, which would trust compiled evaluation. Table~\ref{tab:loc} gives its size.

\paragraph{Untrusted search, checked results.} Two rules compute a candidate by a procedure that is not verified and then check it. The box search proposes a box, and only its probability and its enclosure enter the proof. For least squares, Gaussian elimination proposes a matrix $H$, and the checker tests $HG=I$ for the Gram matrix $G=\E[\tilde x\tilde x^\top]$ in exact arithmetic. This test suffices: if $b$ and $b'$ both solve the normal equations, then $G(b-b')=0$, hence $b-b'=HG(b-b')=0$. The proof therefore needs no theory of determinants, and a mistake in the search or the elimination can only cost a verdict.

\begin{table}[t]
\centering
\caption{The Lean development (Lean and Mathlib \texttt{v4.36.0}).}
\label{tab:loc}
\footnotesize
\setlength{\tabcolsep}{4pt}
\resizebox{\linewidth}{!}{%
\begin{tabular}{@{}lrl@{}}
\toprule
File & Lines & Content \\
\midrule
\lean{Syntax}, \lean{Checker} & 2\,934 & AST, validation, executable checker \\
\lean{Laws} & 1\,306 & laws of the seven primitives \\
\lean{Soundness} & 3\,591 & interface, \lean{check\_sound}, \lean{check\_refute\_sound} \\
\lean{Model/*}, \lean{Model} & 13\,225 & product-measure model, canonical theorems \\
\lean{Sampling} & 35 & plan compiler (proof in \lean{Model/Sampling}) \\
\lean{Main}, \lean{ConcreteModel}, \lean{AxiomAudit}, \lean{DGPType} & 614 & JSON front end, counterexample, audit \\
\midrule
Total & 21\,705 & \\
\bottomrule
\end{tabular}}
\end{table}

\subsection{One rule, end to end}
\label{sec:endtoend}

We follow the exogeneity rule (\textsc{Unc-Het}) of Listing~\ref{lst:regression} from the checker to Mathlib. The other laws follow the same three steps.

\emph{Checker.} The rule is a Boolean function on the AST. It accepts a summand $h\cdot\varepsilon$ of the error when $\varepsilon$ has exact mean $0$, both factors are certified in $L^2$, and $\varepsilon$ reads no draw of $x$ or $h$:
\begin{lstlisting}
def exogPair (xIds : List String) (h eps : Expr) : Bool :=
  eps.isZeroMean && checkInLpExpr eps 2 == .certified &&
  checkInLpExpr h 2 == .certified &&
  listsDisjoint eps.drawIds (xIds ++ h.drawIds)
\end{lstlisting}

\emph{Law.} The soundness proof never reasons about probability directly. It uses a field of \lean{ProbSemantics} whose hypotheses mirror the four conjuncts:
\begin{lstlisting}
uncorr_mul_left : forall x h eps, exprInLp x 2 -> exprInLp h 2 ->
  exprInLp eps 2 -> exprHasMean eps 0 ->
  listsDisjoint eps.drawIds (x.drawIds ++ h.drawIds) = true ->
  exprUncorr x (.mul h eps)
\end{lstlisting}
The soundness lemma for \lean{exogPair} turns each Boolean conjunct into the matching hypothesis, using the soundness of the $L^p$ analysis (\lean{checkInLpExpr\_sound}) and of exact means (\lean{mean\_sound}); disjointness passes through unchanged.

\emph{Model.} In \lean{Model.canonical}, \lean{exprUncorr x u} is \lean{MemLp x 2} $\wedge$ \lean{MemLp u 2} $\wedge$ $\Cov(x,u)=0$ under $P_E$. The 46-line proof shows that the pair $(x,h)$ and $\varepsilon$ read disjoint coordinate blocks of the product measure and are therefore independent (\lean{indepFun\_of\_disjoint}, which rests on \lean{Measure.infinitePi}). Mathlib's \lean{IndepFun.integral\_mul\_eq\_mul\_integral} then gives $\E[xh\varepsilon]=\E[xh]\,\E[\varepsilon]=0$ and $\E[h\varepsilon]=\E[h]\,\E[\varepsilon]=0$, and \lean{covariance\_eq\_sub} turns these into $\Cov(x,h\varepsilon)=0$. Every fact the checker relies on is checked this way, down to Mathlib's measure theory.

\subsection{Verified sampling plans}
\label{sec:sampling}

The infinite product measure $P_D$ of \S\ref{sec:model} is not executable, and a hand-written sampler can differ from the semantics in how it shares draws across rows, clusters and outputs. The Lean function \lean{Sampling.compile} instead turns a row design into a finite vector plan. It does not depend on Mathlib and is part of the \lean{dgptype-check} binary. For a row design $D$, let $R_D$ be its finite set of row indices $(g,j)$ and let $K_D$ be the distinct draw keys in either output expression. The compiler retains the cluster sizes and expressions and selects one vector operation per key: broadcast one value, gather by cluster, or read a fresh value per row. Let $a_D(r,k)$ be the resulting coordinate. The finite set of cells to sample is
\[
  I_D=\{a_D(r,k):r\in R_D,\ k\in K_D\}.
\]
Two reads of one cell share its value, even across outputs. For instance, in Listing~\ref{lst:regression} the cluster effect $a$ uses one cell per cluster, while $w$ uses one per row, shared by $x$ and the formula for $y$. Before emitting a plan, the binary runs \lean{DGP.valid}, which ensures that every draw ID has a single well-formed law.

\begin{theorem}[Joint law of a sampling plan]
For every row design $D$, let $Z$ have independent coordinates indexed by $I_D$, each with its key's primitive law. Let $E_D$ evaluate the compiled plan on these cells in real arithmetic, using the population integral for centring. Then
\[
  \operatorname{Law}(E_D(Z)) =
  \operatorname{Law}\bigl((D.\mathrm{rowVal}(g,j,\omega))_{(g,j)\in R_D}\bigr),
  \qquad \omega\sim P_D ,
\]
where $P_D$ is the canonical product measure on $\Omega_D$.
\end{theorem}
\noindent\emph{Proof.} Couple $Z$ to $\omega$ by restricting $\omega$ to $I_D$. This gives the required product law because the inclusion of $I_D$ is injective. Each compiled address equals the model's slot by cases on the sharing mode. Thus the restricted and original environments agree on all keys read by each expression. By \lean{evalE\_congr} both outputs agree at every row simultaneously (\lean{Sampling.execute\_restrict}). Taking the pushforward law of both sides gives \lean{Sampling.compile\_joint\_law}. Both proofs use only Lean's standard axioms.\hfill$\square$

Because the equality concerns the joint law over all rows in $R_D$, the plan preserves dependence across rows and between outputs, such as within-cluster correlation, draws shared by regressor and error, and global broadcasts. Equality of single-row laws would not imply this.

\subsection{Trust boundary}
\label{sec:trust}

The proofs cover the executable checker and the sampling compiler under ideal plan semantics. We trust the Lean compiler and runtime, the JSON bridge in both directions, and the Python code that executes vector operations and expressions with NumPy and SciPy. The sampling theorem does not establish the law of a pseudorandom generator, bound rounding error or justify approximate centring. It does not cover samplers that bypass the plan compiler. The semantics itself must be read to be trusted: its definitions sit in \lean{Model/Basic.lean} and at the head of each model file.

\section{Implementation}
\label{sec:impl}

\paragraph{Python library.} The package defines frozen dataclasses for the AST and contracts, serializes them to canonical JSON and calls \lean{dgptype-check}. The binary also has a batch mode (one request per line) used for timing.

\paragraph{Sampler.} The call \lean{sample(q, rng)} uses the plan of \S\ref{sec:sampling} for eight designs. These are \lean{IID} and \lean{ConstantBroadcast}, the three clustered designs (\lean{Clustered}, \lean{LinearClustered} and \lean{ClusterLinear}), and \lean{PotentialOutcomes}, \lean{GLM} and \lean{BanditOPE}. On a cache miss, \lean{dgptype-check -{}-sample-plan} validates the design and returns its plan. Python caches plans by binary path and serialized DGP, never random values. Each call draws fresh vectors using the supplied generator. For \lean{PotentialOutcomes}, $y=Y_1-Y_0$; for \lean{GLM}, $y$ is the linear predictor. For \lean{Center(e)} the backend evaluates a closed-form mean when available and otherwise refuses unless the user requests Monte Carlo centring.

Single-observation designs, \lean{Bandit}, \lean{IIDVec}, \lean{TwoSample}, \lean{LinearVec}, \lean{GlmVec} and \lean{GaussianPValues} use separate numerical paths. \lean{AR1}, \lean{SurvivalCox}, \lean{MultinomialLogit} and \lean{WeightedCovShift} can be checked but not yet sampled.

\paragraph{Sampler tests.} The 59 cases in \lean{test\_sample.py} include Kolmogorov--Smirnov (KS) tests of continuous primitives, checks of centring and shared draws, intra-cluster correlation and recovery of the OLS slope. With unequal cluster sizes we compare both outputs to direct NumPy draws from the same seed, repeat with a cached plan and change the cluster sizes between calls. Other tests cover vector rows, two-sample arms, null $p$-value uniformity and the mean IPW reward of tabular bandits.

\paragraph{Use of AI systems.} GPT-6.1 through GPT-6.3 (OpenAI), Claude Opus 5.5 and 5.6 (Anthropic) and Gemini Neon (Google) wrote the Lean proofs and the software code from a proof sketch and software architecture set up by the authors. Lean checks every proof; whether a theorem states what was intended is a human judgment, so \emph{the authors reviewed the theorem statements}.

\paragraph{Intended use.} The checker is meant to run before a simulation. The author of a study writes the DGP once as an AST, states as a contract what the theorem behind the method requires, and calls \lean{check(q, c)}; only a \certified{} design is passed to \lean{sample(q, rng)}. Because both calls read the same AST, the design that was checked is the design that is simulated. The other verdicts call for different responses. \refuted{} means that the design violates the contract: in Listing~\ref{lst:regression}, lowering the number of clusters to 30 or claiming a slope of 2 is refuted, and either the DGP or the claim must change. \unknown{} means only that the rules do not decide; the author can rewrite the DGP, check the conjuncts separately to locate the undecided one, or justify it by hand.

The same gate applies when DGPs are generated rather than written, for example when a program varies a design in search of settings where a method fails. A failure counts against the method only if the design satisfies the method's assumptions, and requiring \certified{} ensures this for every assumption stated in the contract, at the price of discarding some valid designs. In either use, choosing a contract that matches the theorem remains the user's responsibility.

\section{Evaluation}
\label{sec:eval}

We ask: \textbf{RQ1} Are verdicts correct, and how often does \dgptype{} decide? \textbf{RQ2} What does compositional reasoning add over local checking? \textbf{RQ3} How does checking scale with AST size, and what does plan-based sampling cost? We also run a case study on published simulation DGPs (\S\ref{sec:litcase}). All numbers come from scripts in the artifact, run on an Apple M5 Pro laptop (Python 3.12, Lean 4.36).

\subsection{RQ1--RQ2: labelled benchmark}

\paragraph{Benchmark.} 390 labelled specifications in five categories: support and overlap (36), moments (44, of which 8 sub-Gaussian tails), symmetry, independence and distributional contracts (162, of which 36 conditional independence within and outside clusters, censoring and mean independence, 8 conditional dependence, and 24 non-degeneracy, correlation, full rank, atoms and Lipschitz constants), estimands (112), malformed ASTs (36, six of them in contract expressions). Each carries a label---the contract \emph{holds} (194), \emph{fails} (160) or the AST is \emph{malformed}---with a one-line justification in the benchmark file. AI systems wrote the specifications from the authors' descriptions and derived the labels from the semantics, not from the checker's verdicts; the authors reviewed both.

As an independent check, we simulate 204 benchmark records with the sampler. The 187 records with a yes/no outcome all agree with their labels; the other 17 are descriptive. Supports are checked with $2\cdot10^5$ draws; OLS slopes by the mean slope over 300 datasets ($|z|<4$ for ``holds''); Gaussianity, equal laws, symmetry and null uniformity by KS tests; equal variances by a fourth-moment $z$-test; means and bandit values by $z$-tests; PRDS by monotonicity of $\Pr(p_j\ge c\mid p_i\le t)$ in $t$; 68 coefficient labels by least-squares, least-absolute-deviation, Huber and GLM fits on large samples; and collinear designs by the rank of the sample design matrix.
The cases were designed with knowledge of the checker's rules and deliberately include valid specifications outside the rules of the time: cancellations ($X-X$), symmetry arguments ($\Cov(x,a^2)=0$ for symmetric $a$ shared with $x$), a non-zero error mean that only shifts the intercept, degenerate broadcasts, equal laws without a renaming ($Z_1+Z_2$ versus $\sqrt2\,Z_3$), equal variances of a uniform and a normal, and coefficient vectors identified by arguments the rules do not know (quadratic regressors, heteroskedastic symmetric errors for median regression, unbounded GLM regressors). Later rules decide some of these, such as the cancellations, the equal variances and the quadratic regressors.

\paragraph{Baselines.} Both baselines see each primitive in isolation: its parameters, support, $L^p$ membership and boundedness. \emph{Tag} conjunction is an intentionally naive per-primitive metadata baseline: it gives a composite expression a property iff all its primitives have it, treats dependence as a single linear hierarchy (i.i.d.\ $\Rightarrow$ exchangeable $\Rightarrow$ cluster-independent), and reads the declared coefficient directly as the slope. \emph{Local} is the sound restriction of the same information: it decides only single-primitive expressions and constructor-level structure.

\begin{table}[t]
\centering
\caption{RQ1--RQ2: verdicts on 194 valid and 160 invalid specifications and detection of 36 malformed ones (C/U/R = \certified{}/\unknown{}/\refuted{}). Unsound = valid refuted + invalid certified.}
\label{tab:rq1}
\footnotesize
\begin{tabular}{lrrrrrrrr}
\toprule
 & \multicolumn{3}{c}{valid specs} & \multicolumn{3}{c}{invalid specs} & & \\
\cmidrule(lr){2-4}\cmidrule(lr){5-7}
Checker & \textsc{C} & \textsc{U} & \textsc{R} & \textsc{C} & \textsc{U} & \textsc{R} & malformed & unsound \\
\midrule
\dgptype{} & 165 & 29 & 0 & 0 & 44 & 116 & 36/36 & 0 \\
local (sound) & 26 & 168 & 0 & 0 & 143 & 17 & 11/36 & 0 \\
tag conjunction & 67 & 109 & 18 & 22 & 109 & 29 & 11/36 & 40 \\
\bottomrule
\end{tabular}

\begin{tabular}{lcccc}
\toprule
Checker & Support & Moments & Structure & Estimand \\
\midrule
\dgptype{} & 16/21, 15/15 & 24/25, 16/19 & 75/88, 43/74 & 50/60, 42/52 \\
local (sound) & 4/21, 6/15 & 7/25, 8/19 & 15/88, 3/74 & 0/60, 0/52 \\
tag conjunction & 8/21, 8/15 (12) & 17/25, 11/19 (11) & 30/88, 6/74 (13) & 12/60, 4/52 (4) \\
\bottomrule
\end{tabular}

\end{table}

\paragraph{Results.} Table~\ref{tab:rq1} gives the verdicts (top) and the split by category (bottom: certified valid, refuted invalid, unsound count in parentheses). \dgptype{} makes no unsound verdict, detects all malformed ASTs, certifies 165 of 194 valid specifications and refutes 116 of 160 invalid ones (including 16 of 19 invalid moment specifications via the independent-sum, self-square, $\exp$, missing-moment and variance-proxy refutation rules, and the dependence specifications in which a shared draw enters both sides affinely, via the covariance witness).

Its 29 \unknown{} answers on valid specifications fall outside its rules: precision lost to interval arithmetic (the square of a uniform) and, because certification keeps the coarser bounds, to the rational enclosures of $\sigma$, $\exp$ and $\sqrt{\cdot}$; symmetry arguments; designs with more structure than their constructor shows (clustered rows that happen to be i.i.d., a single cluster); equal laws that need more than a renaming; dependence through a map that is not a polynomial, or without correlation ($e^Z$ and $Z$, $X$ and $X^2$); and coefficient vectors identified by arguments the rules do not know (heteroskedastic, asymmetric or correlated errors for median and Huber regression, unbounded GLM regressors). Its 44 \unknown{} answers on invalid specifications are violations without a refutation rule, for example products of bounded and unbounded factors, exponentials of Student-$t$ variables, asymmetric laws (Gamma, Bernoulli$(1/3)$, asymmetric clipping), non-Gaussian products, conditional dependence that enters only through a nonlinear map (confounding through $\sigma$, a collider, missingness not at random), rows that share a cluster effect which is not conditioned on, and Gamma tails, which have all moments but are not sub-Gaussian.

Local checking is sound but certifies only 26 of 194 valid cases, and no estimand, overlap or dependence contract. Tag conjunction certifies 67 but makes 40 unsound verdicts. Among others, it certifies $X^2\in L^4$ for $X\sim t_5$, the slope of endogenous regressions, cluster independence of the broadcast coin, the conditional independence of two independent causes given their sum (a collider), and a repeated regressor as full rank; it refutes $\sigma(X)\in[0,1]$, $0\cdot t_3\in L^4$ and the boundedness of $\exp(\tanh Z)$. Per-primitive metadata cannot be composed without tracking ranges, dependence and shared draws.

\subsection{Designs the rules had not seen}
\label{sec:heldout}

The benchmark above guided the rules, so it does not show how often the checker decides a new design. After release \lean{v0.3.0} was fixed, we therefore assembled a second, held-out benchmark and ran that release on it. It has 103 specifications based on designs from 46 published papers and public packages, none of them a design of our benchmark or case study. The designs come from these sources, but most of the claims do not: for about two thirds of the specifications, the claim to be checked was added when the design was encoded. Many designs were also simplified, for example to fewer covariates, and some were changed on purpose to make a claim false. The benchmark file records the source and the changes for every case.

\paragraph{Labels.} AI agents chose the designs, wrote the specifications and derived the labels (60 \emph{holds}, 43 \emph{fails}); the authors reviewed the specifications and labels. The agents worked from the contract definitions of Table~\ref{tab:contracts} and the constructor documentation, without access to the checker, its proofs or any verdict. A second group of agents labelled the cases again without seeing the first labels, and agreed with them on all 103. Cases and labels were committed before the checker ran on any of them. We simulated 49 labels; the 42 simulations with a yes/no outcome agree with them. The artifact contains the cases without labels, so that others can label them blind.

\begin{table}[t]
\centering
\caption{Release \lean{v0.3.0} on 103 specifications that its rules had not seen; notation as in Table~\ref{tab:rq1}. The baselines do not support 26 of the specifications; these count as \unknown{}.}
\label{tab:heldout}
\footnotesize
\setlength{\tabcolsep}{5pt}
\begin{tabular}{lrrrrrrr}
\toprule
 & \multicolumn{3}{c}{valid specs} & \multicolumn{3}{c}{invalid specs} & \\
\cmidrule(lr){2-4}\cmidrule(lr){5-7}
Checker & \textsc{C} & \textsc{U} & \textsc{R} & \textsc{C} & \textsc{U} & \textsc{R} & unsound \\
\midrule
\dgptype{} & 38 & 22 & 0 & 0 & 32 & 11 & 0 \\
local (sound) & 1 & 59 & 0 & 0 & 43 & 0 & 0 \\
tag conjunction & 13 & 42 & 5 & 2 & 35 & 6 & 7 \\
\bottomrule
\end{tabular}

\begin{tabular}{lcccc}
\toprule
Checker & Support & Moments & Structure & Estimand \\
\midrule
\dgptype{} & 5/9, 3/7 & 9/14, 2/11 & 11/18, 1/10 & 13/19, 5/15 \\
local (sound) & 0/9, 0/7 & 0/14, 0/11 & 1/18, 0/10 & 0/19, 0/15 \\
tag conjunction & 0/9, 3/7 (5) & 6/14, 2/11 (2) & 5/18, 0/10 & 2/19, 1/15 \\
\bottomrule
\end{tabular}

\end{table}

\paragraph{Results.} Release \lean{v0.3.0} decides 49 of the 103 specifications (48\%), against 260 of 354 (73\%) on the benchmark that guided it, and contradicts no label (Table~\ref{tab:heldout}). It certifies 38 of 60 valid specifications but refutes only 11 of 43 invalid ones. The baselines were written before some of the constructors and contracts used here and do not support 26 of the specifications (13 valid, 13 invalid), which we count as \unknown{}. On the other 77, \dgptype{} decides 38 (30 certified, 8 refuted), local checking one, and tag conjunction 26, 7 of them unsoundly. The specifications are not independent: most sources contribute two or more, often variants of one design. The 48\% therefore describes this collection; it is not an estimate of the rate on new designs.

We then used the undecided cases of both benchmarks to design the box search, the exact moments and the normal equations of \lean{v0.4.0}, which decides 59 of the 103 (43 valid certified, 16 invalid refuted), again without contradicting a label. This second number is a development score. We have not evaluated \lean{v0.4.0} on unseen designs, so 48\% for \lean{v0.3.0} is the only evidence we have of this kind.

\subsection{Ablations}
\label{sec:ablation}

To see what each new rule contributes, we removed one family at a time from the checker of \lean{v0.4.0} (Table~\ref{tab:ablation}). Every variant may only turn decided verdicts into \unknown{}, which we checked on all cases. Most of the gain comes from the normal form: without it, 19 decisions are lost on the development benchmark and 6 on the former held-out one. The box search contributes 2 on each, limit points 1 on the second only, and moments of order 3 and above 2 and 1. The families overlap, so the losses do not add up.

Appendix~\ref{app:ablation} repeats the experiment for the older analyses. There, independence from disjoint draw IDs matters most: without it, \lean{v0.3.0} loses 83 of its 260 decisions on the development benchmark and 15 of 49 on the held-out one.

\begin{table}[t]
\centering
\caption{Ablation of the rules added in \lean{v0.4.0}: valid specifications certified and invalid ones refuted, and the change when one family is removed. The polynomial normal form includes the three families below it. Both benchmarks guided these rules.}
\label{tab:ablation}
\footnotesize
\setlength{\tabcolsep}{4pt}
\resizebox{\linewidth}{!}{\begin{tabular}{lccccc}
\toprule
Removed analysis & Support & Moments & Structure & Estimand & All \\
\midrule
\multicolumn{6}{l}{\emph{Development benchmark}} \\
none (certified, refuted) & 16, 15 & 24, 16 & 75, 43 & 50, 42 & 165, 116 \\
box search & 0, $-2$ & 0, 0 & 0, 0 & 0, 0 & 0, $-2$ \\
limit points & 0, 0 & 0, 0 & 0, 0 & 0, 0 & 0, 0 \\
polynomial normal form & 0, 0 & $-2$, 0 & $-1$, $-5$ & $-5$, $-6$ & $-8$, $-11$ \\
moments of polynomials & 0, 0 & 0, 0 & $-1$, $-2$ & $-5$, $-2$ & $-6$, $-4$ \\
moments of order 3 and above & 0, 0 & 0, 0 & 0, 0 & $-2$, 0 & $-2$, 0 \\
normal equations & 0, 0 & 0, 0 & 0, $-1$ & $-3$, $-5$ & $-3$, $-6$ \\
\midrule
\multicolumn{6}{l}{\emph{Former held-out benchmark}} \\
none (certified, refuted) & 5, 6 & 9, 2 & 14, 1 & 15, 7 & 43, 16 \\
box search & 0, $-2$ & 0, 0 & 0, 0 & 0, 0 & 0, $-2$ \\
limit points & 0, 0 & 0, 0 & 0, 0 & 0, $-1$ & 0, $-1$ \\
polynomial normal form & 0, 0 & 0, 0 & $-3$, 0 & $-2$, $-1$ & $-5$, $-1$ \\
moments of polynomials & 0, 0 & 0, 0 & $-3$, 0 & $-2$, $-1$ & $-5$, $-1$ \\
moments of order 3 and above & 0, 0 & 0, 0 & $-1$, 0 & 0, 0 & $-1$, 0 \\
normal equations & 0, 0 & 0, 0 & $-1$, 0 & $-2$, $-1$ & $-3$, $-1$ \\
\bottomrule
\end{tabular}
}
\end{table}

\subsection{RQ3: scaling}

We benchmarked 30 random ASTs per family and size from 10 to 5\,000 nodes across four families (random sum/product trees, \lean{ClusterLinear} designs, deep unary chains, and adversarial left-deep product chains). At 10 to 50 nodes, checking takes 0.5--6\,$\mu$s inside the binary for the first three families, 2--34\,$\mu$s for product chains, and 18--19\,ms end-to-end (medians, dominated by process start-up and JSON). At 5\,000 nodes, median in-binary checking takes 2.1\,ms for random sum/product trees, 6.9\,ms for \lean{ClusterLinear} designs and 5.7\,ms for unary chains, but 0.72\,s (1.6\,s p99) for adversarial product chains up to 2\,410 deep. At 1\,000 nodes these chains take 10\,ms. Tabulating $L^{p}, L^{2p}, L^{4p},\dots$ per node eliminated an earlier exponential blow-up in product nesting depth (46\,s at depth 18), and the tabulated checker agreed with the original on 5\,000 differential tests.

The rules added in \lean{v0.4.0} run only on queries that would otherwise be \unknown{}. On the same ASTs in one session, the medians of the first three families differ from those of \lean{v0.3.0} by less than 10\%. Undecided queries cost more: the median of product chains, two thirds or more of which are \unknown{}, rises from 3.9 to 33\,$\mu$s at 50 nodes and from 5.4 to 10\,ms at 1\,000 nodes, and the slowest input with at most 50 nodes, an unsuccessful box search, takes 87\,ms. The new rules decide 12 of the 146 generated queries that \lean{v0.3.0} leaves \unknown{}, a smaller share than on the benchmarks.

\paragraph{Sampling cost.} We timed the 400-row clustered regression of Listing~\ref{lst:regression} (\lean{eval/sampling.py}). An uncached call takes a median of 18.1\,ms over 21 calls, including process start-up, validation, compilation and sampling. With the plan cached, a dataset takes 70\,$\mu$s (median over 21 blocks of 100 draws), against 100\,$\mu$s for the previous Python sampler (\lean{v0.1.0}, revision \lean{c0b06a3}) in the same environment. At these medians, the uncached call pays for itself after about 600 datasets from the same DGP. The first 100 datasets from seed 1 are byte-for-byte identical under both samplers. These measurements concern one design and were made with \lean{v0.3.0}; the sampling compiler and the sampler have not changed since.

\subsection{Case study: published simulation DGPs}
\label{sec:litcase}

To test \dgptype{} beyond author-written benchmarks, we encoded eleven simulation designs from ten published papers in cluster-robust regression, robust inference under heteroskedasticity, robust estimation, conformal prediction, causal inference and missing-data studies (Table~\ref{tab:litcase}; 20 checks). Each encoding is classified as \emph{Exact} (equations encoded directly), \emph{Red.}\ (a reduction that preserves the queried property, isolating the error law, the propensity or the clipped overlap range), or \emph{Adapt.}\ (an illustrative single-covariate adaptation). Verdicts are judged against the semantics of the encoded ASTs.

\begin{table}[t]
\centering
\caption{Equation-audited case study of eleven simulation designs from ten published papers (20 checks: 15 \certified{}, 5 \refuted{}, 0 unsound against the encoded ASTs). C/R: \certified{}/\refuted{}. Contracts: \lean{Clust} = \lean{ClusterIndep}, \lean{DesLp} = \lean{DesignInLp}, \lean{Supp} = \lean{HasSupport}, \lean{RowExch} = \lean{RowExchangeable}, \lean{ols(v)} and \lean{ate(v)} = \lean{NamedTarget} with \lean{"ols\_slope"} and \lean{"ate"} (the latter: uniform overlap $\wedge\;\E[Y(1)-Y(0)]=v$), \lean{exog} = \lean{MeanIndep(u,[x],0)}, \lean{unconf} = \lean{CondIndep([W],[Y0,Y1],X)} for the treatment $W=\mathbf 1\{e(X)>U\}$, and \lean{MAR} = \lean{CondIndep([R],[Y],[Z])} for the missingness indicator $R$.}
\label{tab:litcase}
\scriptsize
\setlength{\tabcolsep}{3pt}
\resizebox{\linewidth}{!}{\begin{tabular}{@{}lllll@{}}
\toprule
Source & Enc. & Encoded DGP & Contract & Verdict \\
\midrule
Cameron et al.~\cite{cameron2008bootstrap} & Exact & Clustered het.\ $3x\nu$, $\beta_1{=}1$ & \lean{Clust(30)}$\wedge$\lean{DesLp(4)}$\wedge$\lean{ols(1)} / \lean{exog} & C / C \\
Pustejovsky \& Tipton~\cite{pustejovsky2018small} & Adapt. & Random-slope, $t_5$ & \lean{Clust(30)}$\wedge$\lean{DesLp(4)}$\wedge$\lean{ols(1)} / \lean{exog} & C / C \\
Godfrey~\cite{godfrey2006tests} & Red. & Error law $\varepsilon\sim t_5$ & \lean{InLp(4)} & C \\
Romano \& Wolf~\cite{romano2017wls} & Exact & $x\sim\mathcal{U}(1,4)$, $u{=}x\varepsilon$, $\beta_1{=}0$ & \lean{DesLp(4)}$\wedge$\lean{ols(0)} / \lean{exog} & C / C \\
Sun et al.~\cite{sun2020adaptive} & Red. & Error law $t_{1.5}$ & \lean{InLp(5/4)} / \lean{InLp(2)} & C / R \\
Lei et al.~\cite{lei2018conformal} & Red. & i.i.d.\ $t_2$ error & \lean{RowExch} / \lean{InLp(2)} & C / R \\
Nie \& Wager~\cite{nie2021rlearner} & Red. & A: $\tau{=}(x_1{+}x_2)/2$ vs.\ C: $\sigma(-(x_2{+}x_3))$ & \lean{ate(1/2)} / \lean{ate(1)} / \lean{unconf} & C / R / C, C \\
\texttt{DoubleML}~\cite{bach2022doubleml,chernozhukov2018dml} & Red. & \texttt{make\_irm}: $\sigma(X^\top\beta)$ & \lean{Supp(0.01,0.99)} / \lean{unconf} & R / C \\
Kang \& Schafer~\cite{kang2007demystifying} & Exact & $\sigma(-Z_1{+}0.5Z_2{-}0.25Z_3{-}0.1Z_4)$ & \lean{Supp(0.01,0.99)} / \lean{MAR} & R / C \\
Imbens \& Koles\'ar~\cite{imbens2016robust} & Red. & Covariate law $\exp(\mathcal{N})$ & \lean{InLp(4)} & C \\
\bottomrule
\end{tabular}
}
\end{table}

Four patterns stand out in Table~\ref{tab:litcase}. First, \dgptype{} certifies classic regression designs automatically: Cameron et al.'s heteroskedastic clustered regression~\cite{cameron2008bootstrap} (exact, $\beta_1=1$), Romano and Wolf's bounded-design heteroskedastic regression~\cite{romano2017wls} (exact, $\beta_1=0$), Pustejovsky and Tipton's random-slope panel adaptation with $t_5$ noise~\cite{pustejovsky2018small}, Godfrey's $t_5$ error law, just inside $L^4$~\cite{godfrey2006tests}, and Imbens and Koles\'ar's lognormal covariate $X=\exp(Z)\in L^4$~\cite{imbens2016robust}. Second, procedure-specific contracts separate stress tests from assumption-compliant regimes on the \emph{same} error law: Sun et al.'s $t_{1.5}$ error~\cite{sun2020adaptive} is \certified{} for Adaptive Huber's $L^{5/4}$ requirement and \refuted{} for OLS's $L^2$; Lei et al.'s i.i.d.\ $t_2$ data~\cite{lei2018conformal} is \certified{} for conformal \lean{RowExchangeable} and \refuted{} for $L^2$.

Third, the checker makes overlap boundaries explicit on causal and missing-data designs. Nie and Wager~\cite{nie2021rlearner} draw $Y=b(X)+(W-\tfrac12)\tau(X)+\kappa\varepsilon$, which we encode as the potential outcomes $Y(0)=b-\tau/2+\varepsilon$ and $Y(1)=b+\tau/2+\varepsilon$ ($\kappa=1$; the noise scale enters none of the queried contracts). Setup~A has active covariates $x_1,\dots,x_5\sim\mathcal{U}(0,1)$, propensity $\mathrm{trim}_{0.1}\sin(\pi x_1x_2)$ with $\mathrm{trim}_{0.1}(t)=\max(0.1,\min(t,0.9))$, baseline $\sin(\pi x_1x_2)+2(x_3-\tfrac12)^2+x_4+\tfrac12x_5$ and treatment effect $\tau(x)=(x_1+x_2)/2$ (mean $1/2$). The only change is $\pi\mapsto355/113$, which keeps the overlap range $[0.1,0.9]$ and the covariates that treatment and outcomes read; the design is \certified{} for \lean{ate(1/2)}. Setup~C uses the unclipped propensity $\sigma(-(x_2+x_3))$ with Gaussian covariates and $\tau=1$; we replace the softplus baseline $2\log(1+e^{x_1+x_2+x_3})$ by its argument, which reads the same covariates and cancels in $Y(1)-Y(0)$. In both setups the published experiments add covariates that enter neither the treatment nor the outcome equations; we omit them, so the encodings read $x_1,\dots,x_5$ in Setup~A and $x_1,x_2,x_3$ in Setup~C. \dgptype{} refutes \lean{ate(1)} because its uniform-overlap conjunct fails. For the Gaussian-logistic propensities of \texttt{DoubleML}'s \texttt{make\_irm\_data}~\cite{bach2022doubleml,chernozhukov2018dml} (a 3-covariate slice that keeps the unbounded Gaussian index) and of Kang and Schafer~\cite{kang2007demystifying} (the exact 4-covariate formula), the table queries the 1\% bound \lean{HasSupport(0.01,0.99)}, and both verdicts refute exactly that bound. The rule behind them gives more: the Gaussian index has full support, so it refutes every bound $[\eta,1-\eta]$, and strict uniform overlap $\Pr(\eta\le e(X)\le 1-\eta)=1$ fails for every $\eta>0$.

Fourth, assumptions that these papers state only in words are now checked: the exogeneity $\E[u\mid x]=0$ of the three regression designs, including the heteroskedastic errors $3x\nu$ and $x\varepsilon$, which are not independent of $x$; the unconfoundedness of both Nie and Wager setups, given all covariates entering their treatment and outcome equations, and of \texttt{DoubleML}'s treatment, each written as $\mathbf 1\{e(X)>U\}$ as their code draws it; and missingness at random in Kang and Schafer's design. All seven are \certified{}. Conditioning on fewer covariates than the treatment reads is not enough: in Setup~A, unconfoundedness given $x_1$ alone is not certified, since the treatment and $\tau$ both read $x_2$.

\paragraph{Designs in public software.} Simulation designs can lose their target without visible symptoms; Karim~\cite{karim2026plasmode} documents such a case in a plasmode simulator. While reading the data generators of open-source packages, we noticed two more: a survival design for the Cox model whose covariate effects can vary over time, so that its hazards need not be proportional, and a regression design whose treatment is a function of the covariates, so that its declared effect is not identified when the nuisance function is unknown. The checker did not search for them, but both can be stated as \lean{CondIndep} contracts, and its verdicts separate each design from a corrected version. Such properties are hard to see in simulation output, which is a reason for checking designs before running them. Appendix~\ref{app:generators} gives the details.

\paragraph{Threats to validity.} The benchmark is small and was designed with knowledge of the rules; we mitigate this with label justifications, Monte Carlo checks of the support and estimand labels, and deliberate out-of-rule cases, and release it for extension. The benchmark has also guided the rules: a classification of the \unknown{} answers of release \lean{v0.1.0} (88 of 160 invalid specifications refuted) led us to add the refutations of cluster counts, estimand values, missing regression moments and unequal two-sample arms, which decide 12 more cases. The rule (\textsc{OLS-Ref}) was added after we saw that the example of \S\ref{sec:overview} was \unknown{}, and decides 3 more. The rules of \lean{v0.4.0} were designed from the \unknown{} answers on both benchmarks and decide 13 more invalid and 8 more valid specifications. The increase to 116 therefore shows that these rules work as intended, not how often they would apply to unseen designs. The gap between 73\% and 48\% for \lean{v0.3.0} (\S\ref{sec:heldout}) shows how large the difference can be, and there is no such measurement for \lean{v0.4.0}. The labels of both benchmarks were generated by AI and, although reviewed by the authors, could share misreadings of the contract definitions. Soundness does not depend on the benchmark---it is a theorem---but precision does.

\section{Related Work}
\label{sec:related}

\paragraph{Program logics for probabilistic programs.} Probabilistic separation logic~\cite{barthe2020psl} reads separating conjunction as independence; Lilac~\cite{li2023lilac} extends it to continuous distributions and conditioning, Ellora~\cite{barthe2018ellora} supports assertion-based reasoning about expectations and probabilities, and Polaris and Clutch~\cite{tassarotti2019csl,gregersen2024clutch} bring probabilistic reasoning to Iris. These logics prove rich properties of general programs with manual proofs per program. \dgptype{} restricts the language to DGP combinators so that a sound checker, verified once, answers the assumption questions that statisticians ask without proofs. Our rule that draws with disjoint IDs are independent (\S\ref{sec:sound}) is the restricted, automatic counterpart of separating conjunction; independence from disjoint randomness also underlies Bluebell~\cite{bao2025bluebell} and structural causal models~\cite{pearl2009causality}.

\paragraph{Automated analysis of probabilistic programs.} PSI~\cite{gehr2016psi} computes exact symbolic densities; Mora and Polar~\cite{bartocci2020mora,moosbrugger2022polar} compute moment invariants of polynomial probabilistic loops; central-moment and tail analyses bound costs~\cite{wang2021cma,kura2019tail}. These tools compute exact quantities of a program and are not themselves verified. Our exact moments cover far fewer programs, polynomials of bounded size without loops, but are part of the Lean soundness proof. LASAPP~\cite{boeck2024lasapp} formulates static analyses once for five probabilistic programming languages; its four provably correct analyses extract model dependencies, check the requirements of Hamiltonian Monte Carlo, verify constraints on distribution parameters, and check that a model and an inference guide are compatible. It runs on existing models in those languages; its correctness proofs are pen-and-paper proofs for a small core language, separate from the implementation. \dgptype{} accepts a narrower input, a simulation DGP in its own language, and checks a different kind of property: contracts on the population law that the design induces, such as uniform treatment overlap or the value of a population regression slope, with a machine-checked proof that covers the executable checker itself, for both certification and refutation. For $X\sim\mathcal N(0,1)$ and a treatment drawn with probability $p=\sigma(X)$, a parameter check confirms that $p$ is a legal Bernoulli parameter; \dgptype{} refutes the overlap assumption $0.05\le p\le0.95$ a.s., because the Gaussian tails give positive probability to propensities outside that interval. The program is valid; the statistical assumption is false. Likewise, a valid regression simulation fails the slope contract when a shared draw makes the regressor and the error correlated (\S\ref{sec:overview}).

\paragraph{Verified checkers and formal probability.} Verified compilers and static analyzers~\cite{leroy2009compcert,jourdan2015verasco} established that an analyzer can be proved sound against a formal semantics; verified interval computations~\cite{melquiond2008interval} are the closest relative of our enclosures. Probability has been formalized in Isabelle~\cite{hoelzl2011measure}, in Coq~\cite{audebaud2009alea,affeldt2014infotheo,affeldt2023skernels} and in Lean's Mathlib~\cite{mathlib2020lean}, which provides the measure theory we build on. Zar~\cite{bagnall2023zar} compiles discrete probabilistic programs with loops and conditioning to samplers proved in Coq to draw from the specified distribution. Our primary question is instead whether the specified law satisfies a statistical contract. Unlike Zar's, our sampling result covers a plan rather than the executable sampler itself, leaving primitive generators and numerical execution trusted, but it applies to continuous as well as discrete distributions (\S\ref{sec:sampling}).

\paragraph{Statistical languages and testing.} Tea, Tisane and rTisane~\cite{jun2019tea,jun2022tisane,jun2024rtisane} select statistical analyses from declared study designs and assumptions, checking some assumptions empirically on data; probabilistic programming languages~\cite{carpenter2017stan,bingham2019pyro,abrilpla2023pymc,narayanan2016hakaru,holtzen2020dice} target inference; ProbFuzz and Storm~\cite{dutta2018probfuzz,dutta2019storm} test and debug probabilistic programming systems. None of them certifies properties of a simulated DGP. Guidance for simulation studies~\cite{morris2019simulation} asks authors to state the DGP and its assumptions; \dgptype{} makes the statement checkable.

\section{Conclusion}

\dgptype{} checks the assumptions and target parameters of a DGP without asking users to write proofs. For eight row designs, it also compiles the Lean specification into a finite sampling plan whose ideal execution provably preserves the joint law of all rows. Extending plan compilation to conditional response models and bounding floating-point execution error remain open. Other directions include PRDS beyond equicorrelated blocks, identification under heteroskedastic or dependent errors for median and Huber regression and for GLMs with unbounded regressors, richer causal estimands, nested designs with hierarchical exchangeability, and refutation rules for asymmetric laws, heteroskedastic products and time-series dependence.

\paragraph{Artifact availability.} The complete Lean~4 development, Python library, 390-specification benchmark, evaluation scripts, and reproducible Docker artifact are available at \url{https://github.com/yangleicq/dgptype} (this version of the paper describes release \lean{v0.4.0}; the scripts rebuild \lean{v0.3.0} from its tag for \S\ref{sec:heldout} and Appendix~\ref{app:ablation}) and will be permanently archived upon publication.

\paragraph{Author contributions.} \textbf{Lei Yang:} Conceptualization, Methodology, Software, Validation, Investigation, Writing -- original draft, Writing -- review and editing. \textbf{Fei Jiang:} Conceptualization, Methodology, Validation, Writing -- review and editing. \textbf{Tianyu Ding:} Validation, Writing -- review and editing. \textbf{Yi Wang:} Validation, Writing -- review and editing. All authors approved the final version and agree to be accountable for the work.

\paragraph{Use of generative AI.} During the preparation of this work the authors used GPT-6.1 through GPT-6.3 (OpenAI), Claude Opus 5.5 and 5.6 (Anthropic) and Gemini Neon (Google). These systems wrote the Lean proofs and the software code, working from a proof sketch and software architecture set up by L.Y. L.Y. reviewed the theorem statements, F.J. reviewed the proof sketch, and T.D. reviewed the software architecture. Lean checks the proofs independently of how they were written, but it cannot establish that the formal definitions express the intended statistical concepts; that judgment is the authors'. For the first benchmark, the authors planned the cases and described the DGPs in natural language, and AI systems wrote the specifications and labels. For the second, the authors set the overall plan, and AI agents chose the designs and wrote the specifications and labels. The authors reviewed the specifications and labels of both (\S\ref{sec:eval}). The manuscript was drafted by the authors with AI assistance, and Figure~\ref{fig:arch} was drawn with AI help. After using these tools, the authors reviewed and edited the content as needed and take full responsibility for the content of this paper.

\bibliographystyle{splncs04}
\bibliography{refs}

\appendix
\section{Further contracts}
\label{app:contracts}

Table~\ref{tab:contracts} gives the meaning of every contract. The paragraphs below give the rules for the contracts not covered in \S\ref{sec:lang}.

\begin{table}[t]
\centering
\caption{Contracts and their meaning (\lean{ProbSemantics.satisfies} in the concrete model).}
\label{tab:contracts}
\footnotesize
\setlength{\tabcolsep}{4pt}
\resizebox{\linewidth}{!}{%
\begin{tabular}{@{}ll@{}}
\toprule
Contract & Meaning \\
\midrule
\lean{HasSupport(lo,hi)} & $\Pr(\llbracket e\rrbracket\in[\mathit{lo},\mathit{hi}])=1$, $e$ the primary expression \\
\lean{InLp(p)}, \lean{Bounded} & $\llbracket e\rrbracket\in L^p$, resp.\ $L^\infty$ (Mathlib \lean{MemLp}) \\
\lean{DesignInLp(p)} & $\llbracket x\rrbracket,\llbracket u\rrbracket\in L^p$ for \lean{ClusterLinear} \\
\lean{RowExchangeable} & joint law of the rows invariant under row permutations \\
\lean{ClusterIndep(minG)} & $\ge\mathit{minG}$ clusters; clusters mutually independent \\
\lean{NamedTarget("ols\_slope",v)} & each row: $x,y\in L^2$, $\Var(x)\ne0$, $\Cov(x,y)=v\Var(x)$ \\
\lean{NamedTarget("ate",v)} & $\exists\eta>0.\ \Pr(\eta\le e(X)\le 1-\eta)=1$ and $\E[Y(1)-Y(0)]=v$ \\
\lean{NamedTarget("mean\_diff",v)} & two-sample mean contrast: $e_1,e_2\in L^1$ and $\E[e_1]-\E[e_2]=v$ \\
\lean{NamedTarget("glm\_slope",v)} & declared coefficient $v=\beta_1$ plus bounded linear predictor $\eta\in L^\infty$ (no score equation) \\
\lean{NamedTarget("policy\_value",v)} & \lean{BanditOPE}: $\exists\eta>0.\ \Pr(\eta\le e_p\le 1-\eta)=1$ and $\E[R]=v$ \\
 & \lean{Bandit}: overlap for some $\eta>0$ and $\E_\mu[\pi(A\mid C)\,m(C,A)/\mu(A\mid C)]=v$ \\
\lean{NamedTarget("mean",v)} & i.i.d.\ row mean $\E[\llbracket e\rrbracket]=v$ (with $e\in L^1$) \\
\lean{Gaussian} & $\llbracket e\rrbracket\sim\mathcal{N}(\mu,v)$ for some $\mu$ and $v\ge0$ ($v=0$: a Dirac mass) \\
\lean{JointlyGaussian} & every linear combination $\sum_j a_j\llbracket e_j\rrbracket$ of an \lean{IIDVec} row is Gaussian \\
\lean{EqualLaw}, \lean{EqualScale} & \lean{TwoSample} arms: equal laws, resp.\ $e_1,e_2\in L^2$ and $\Var(e_1)=\Var(e_2)$ \\
\lean{Symmetric(c)} & $\llbracket e\rrbracket-c$ and $c-\llbracket e\rrbracket$ have the same law \\
\lean{NullsUniform} & $p_i\sim\mathrm{U}[0,1]$ for every $i$ with $\mu_i=0$ \\
\lean{Overlap(eta)} & $\eta>0$ and $\eta\le\mu(a\mid c)$ (\lean{Bandit}) or $\eta\le\mathrm{softmax}_k(0,\eta_1,\dots)$ a.s.\ (\lean{MultinomialLogit}) \\
\lean{Component(j,c)} & component $j$ of an \lean{IIDVec} row, as an \lean{IID} design, satisfies $c$ \\
\lean{Prds} & for every null $i$ and increasing measurable $D$, $\Pr(p\in D\mid p_i=t)$ has a version nondecreasing in $t$ \\
\lean{NamedCoef("ols\_coef",j,v)} & $\tilde x=(1,x)\in L^2$, $y\in L^2$, the normal equations $\E[\tilde x(y-\tilde x^\top b)]=0$ have a unique root $b$, and $b_j=v$ \\
\lean{NamedCoef("median\_coef",j,v)} & $\tilde x\in L^1$ and the sign-score equation $\E[\tilde x\,\mathrm{sgn}(y-\tilde x^\top b)]=0$ ($\mathrm{sgn}(0)=0$) has a unique root $b$ with $b_j=v$ \\
\lean{HuberCoef(k,j,v)} & the same with $\psi_k(t)=\max(-k,\min(k,t))$ in place of $\mathrm{sgn}$ \\
\lean{NamedCoef("glm\_coef",j,v)} & all score integrands are integrable and $\E[\tilde x\,w(\tilde x^\top b)(y-\mu(\tilde x^\top b))]=0$ has a unique root $b$ with $b_j=v$ \\
\lean{Stationary} & \lean{AR1}: stability and innovation-moment conditions ($|\phi|<1$ and $\varepsilon\in L^2$) \\
\lean{IndepCensoring} & \lean{SurvivalCox}: $C\perp T\mid X$ for the censoring time $C$ and the event time $T=E\,e^{-\eta}$, $E\sim\mathrm{Exp}(1)$ (reserved draw), $C\ge0$ a.s., and $\eta\in L^\infty$ \\
\lean{CondIndep(as,bs,cs)} & $A\perp B\mid C$ for the vectors $A,B,C$ of the listed expressions: Mathlib's \lean{CondIndepFun} for the joint law of $(C,A,B)$ \\
\lean{Dependent(as,bs,cs)} & $\neg(A\perp B\mid C)$: the negation of \lean{CondIndep} \\
\lean{MeanIndep(e,cs,m)} & $e\in L^1$ and $\E[e\mid\sigma(C)]=m$ a.s.\ (Mathlib's conditional expectation) \\
\lean{ClusterCondIndep(cs)} & in every cluster, the rows $R_j=(x_j,y_j)$ are mutually conditionally independent given the values $C$ of \lean{cs}: Mathlib's \lean{iCondIndepFun} for the joint law of $(C,R_1,\dots,R_m)$ \\
\lean{NonDegenerate} & the law of $e$ is not a point mass \\
\lean{Correlated(a,b)} & $a,b\in L^2$ and $\Cov(a,b)\neq0$ (e.g.\ instrument relevance) \\
\lean{FullRankDesign} & \lean{LinearVec}, \lean{GlmVec}: $1,x_1,\dots,x_K$ affinely independent a.s.\ (identification) \\
\lean{SubGaussian(c)} & $e-\E e$ has Mathlib's \lean{HasSubgaussianMGF} with variance proxy $c\ge0$: $\E e^{t(e-\E e)}\le e^{ct^2/2}$ for all $t$ \\
\lean{NoAtoms} & $\Pr(e=c)=0$ for every $c$ (no ties) \\
\lean{Lipschitz(e,xs,L)} & $|e(\omega)-e(\omega')|\le L\max_i|x_i(\omega)-x_i(\omega')|$ for all $\omega,\omega'$: $e$ is an $L$-Lipschitz function of $x_1,\dots,x_k$ \\
\lean{WeightedExchangeable} & \lean{WeightedCovShift}: weight positivity and integrability ($w>0$ a.s.\ and $w\in L^1$) \\
\lean{Conj(c1,c2)} & both \\
\bottomrule
\end{tabular}}
\end{table}

\paragraph{Dependence.} Some assumptions are dependences: confounding is present, a random effect makes the observations of a cluster dependent, censoring is informative. \lean{Dependent(as,bs,cs)} states $\neg(A\perp B\mid C)$. It is certified by the three refutation rules of \lean{CondIndep} (a non-degenerate expression independent of $C$ that is listed on both sides, the covariance witness, or a non-zero exact covariance; the last two are applied to the parts of $a$ and $b$ that remain after removing the functions of $C$) and refuted by its certification rule (disjoint remaining draws), so its soundness theorems reuse those of \lean{CondIndep}. \lean{Correlated(a,b)} states $\Cov(a,b)\neq0$, which implies marginal dependence, \lean{Dependent([a],[b],[])}, but not dependence given other variables: $a=c+x$ and $b=c+y$ with independent $c,x,y$ are correlated yet independent given $c$. \lean{Dependent} also covers $e^Z$ against itself, where the shared expression enters nonlinearly. Dependence visible only through nonlinear functions, as between $X$ and $X^2$, stays \unknown{}: the tempting rule ``two non-constant functions of one draw are dependent'' is unsound, since $\mathrm{sign}(X)$ and $|X|$ are independent for symmetric $X$.

\paragraph{Rows within a cluster.} \lean{ClusterCondIndep(cs)} states the assumption behind random-effects models: within a cluster, rows are independent given the cluster effects. It is certified when \lean{cs} reads only draws shared within a cluster (cluster-level or global IDs) and every draw of the row observables outside the holes of \lean{cs} is row-level. Given a random intercept $a$, the rows of $x_{gj}=a_g+e_{gj}$ are certified; with a random slope, $u=a+b\,x+e$, conditioning on $a$ alone is not enough, since the rows still share $b$. The proof reindexes the coordinates of cluster $g$ into a shared block $t$ and one block $r_j$ per row; the blocks are independent copies of the expression-level product measure, $C=c(t)$ and $R_j=F(C,r_j)$. Fubini gives $P(C\in B,\ R_j\in A_j\ \forall j\in S)=\int_B\prod_{j\in S}P(F(z,\cdot)\in A_j)\,d\,\mathrm{law}(C)$, which identifies every conditional probability given $C$ as a product, and Mathlib's characterization of \lean{iCondIndepFun} by conditional expectations of intersections concludes.

\paragraph{Regularity contracts.} Six contracts state conditions that theorems assume of a single variable or a design.
\begin{itemize}
\item \lean{NonDegenerate} reuses the non-degeneracy analysis of the moment rules, certifies a non-zero exact variance, and refutes constants, including expressions whose draws cancel.
\item \lean{Correlated(a,b)} is instrument relevance, $\Cov(Z,X)\neq0$: it is certified by the covariance witness of \lean{CondIndep} (affine expressions in non-degenerate, finite-variance draws whose coefficient products on shared draws have one sign, one of them non-zero) or by a non-zero exact covariance, and refuted for expressions with disjoint draws, which are independent and hence uncorrelated, or when the exact covariance is zero, as for $Z+V$ and $Z-V$.
\item \lean{FullRankDesign} exposes the affine-independence check of the regression estimands as a contract, certifies a regular Gram matrix, and refutes an exact linear dependence such as a constant regressor or $x$ and $2x+1$.
\item \lean{SubGaussian(c)} uses Mathlib's \lean{HasSubgaussianMGF}: a normal draw with standard deviation $s$ has proxy $s^2$ (from its moment-generating function), a bounded expression has Hoeffding's proxy $(b-a)^2/4$ with $[a,b]$ the derived support, proxies scale by $k^2$ and add over independent summands, and a larger claimed proxy is implied. It is refuted when a refuted $L^p$ moment exists (a sub-Gaussian variable has all moments, so Student-$t$ laws are refuted) or when a normal draw is given a proxy below its variance; light-tailed but not sub-Gaussian laws such as Gamma, which have all moments, remain \unknown{}.
\item \lean{NoAtoms} certifies continuous draws, non-zero scalings, injective maps and $|\cdot|$, an independent sum with one atomless summand and an independent product of atomless factors (both by Fubini: $\Pr(X+Y=c)=\int\Pr(X=c-y)\,d\,\mathrm{law}(Y)$), and refutes finitely valued expressions (Bernoulli and categorical draws, indicators) and constants such as $X-X$.
\item \lean{Lipschitz(e,xs,L)} computes a constant compositionally on the evaluation with holes: $1$ at a hole, $l_1+l_2$ for sums, $|c|\,l$ under scaling, $l/4$ for $\sigma$ (from $\sigma'=\sigma(1-\sigma)\le1/4$), $l$ for $\tanh=2\sigma(2\,\cdot)-1$, $\sin$, $|\cdot|$, clipping and centring; draws outside the holes, $\exp$ and products return no constant.
\end{itemize}

\paragraph{Distributional contracts.}
\begin{itemize}
\item \lean{Gaussian} is certified for affine combinations of normal draws in which IDs may repeat ($x=Z_1$, $y=\rho Z_1+\sqrt{1-\rho^2}\,Z_2$): such an expression is a constant plus a finite real combination of independent normal coordinates. The same class gives \lean{JointlyGaussian} on \lean{IIDVec}, and a bounded non-degenerate expression is refuted, since a Gaussian law is a Dirac mass or unbounded.
\item \lean{EqualLaw} is certified when $e_2$ is $e_1$ with its draws renamed by a map that is injective on $\ids(e_1)$ and keeps every declared law; the checker computes a candidate renaming and then verifies it, so soundness does not depend on how it was found. It is refuted when exact means or variances differ; \lean{EqualScale} compares the exact variances ($\Var(\sqrt{c}\,e)=c\Var(e)$, independent sums add; for shared draws, from the normal form).
\item \lean{Symmetric(c)} derives a centre: $\mu$ for normals and for truncations symmetric about $\mu$, $0$ for $t_\nu$, $(a+b)/2$ for uniforms, $1/2$ for a fair coin, $kc$ under scaling, $c_1+c_2$ for independent sums, $0$ under the odd maps $\sin$, $\tanh$, \lean{SqrtScale} and symmetric \lean{Clip} applied to a $0$-symmetric expression, $1/2$ under $\sigma$ and $\Phi$ of a $0$-symmetric expression, and $0$ for $X_a-X_b$ with distinct IDs and equal laws, which covers the Laplace law $\sqrt{1/2}\,(G_1-G_2)$ with $G_i\sim\mathrm{Gamma}(1)$. A different derived centre is refuted, because a law is symmetric about at most one point.
\item \lean{NullsUniform} is certified for every valid \lean{GaussianPValues}: each null $z_i$ is a unit-variance Gaussian, and $1-\Phi(Z)\sim\mathrm{U}[0,1]$ by the probability integral transform, which we prove because Mathlib lacks it.
\item For \lean{Bandit}, \lean{Overlap(eta)} is decided exactly on the rational tables. For \lean{NamedTarget("policy\_value", v)}, the target is certified when every supported context has $\mu(a\mid c)>0$ and $v=\sum_c q_c\sum_a\pi(a\mid c)\,m(c,a)$ (which the model proves equal to the IPW mean), refuted when the value differs or some supported $(c,a)$ has $\mu(a\mid c)=0<\pi(a\mid c)$, and returns \unknown{} when a supported context has an unused zero-logging action ($\mu(a\mid c)=\pi(a\mid c)=0$).
\end{itemize}

\paragraph{Positive dependence.} \lean{Prds} is positive regression dependence on the nulls in the strong form of Benjamini and Yekutieli~\cite{benjamini2001control}, the condition under which the Benjamini--Hochberg procedure~\cite{benjamini1995controlling} controls the false discovery rate. It is certified for every valid \lean{GaussianPValues} with $\rho\ge0$. The proof avoids association inequalities, which Mathlib lacks for continuous product measures, and uses Gaussian regression instead. In a block with factor $f$, $V=f-\sqrt\rho\,z_i$ is uncorrelated with $z_i$ and jointly Gaussian with it, hence independent of it. So every $z_j$ is $\rho z_i$, or $0$ outside the block, plus noise independent of $z_i$. Because $p=1-\Phi(z)$ is decreasing in each coordinate, $t\mapsto\Pr(p\in D\mid p_i=t)$ is nondecreasing for increasing $D$, and Fubini turns this into a version of the conditional probability. For $\rho<0$, \lean{Prds} is refuted when a null shares its block with another coordinate $j$: $\Pr(p_j\ge\frac12\mid p_i=t)$ is then strictly decreasing, so no nondecreasing version exists. Other $\rho<0$ designs are \unknown{}.

\paragraph{Coefficient vectors.} For \lean{LinearVec} and \lean{GlmVec} the coefficient contracts are identification theorems: each states that a population estimating equation has a \emph{unique} root and names one of its coordinates. All of them need affine independence of $1,x_1,\dots,x_K$ ($d_0+\sum_kd_kx_k=0$ a.s.\ forces $d=0$), which is nonsingularity of $\E[\tilde x\tilde x^\top]$ for $x\in L^2$. It is certified when the regressors split into draw-disjoint groups, each a single non-degenerate expression or a set of rational-affine combinations of independent non-degenerate draws with linearly independent coefficient rows (exact Gaussian elimination), or when the Gram matrix is computed from exact moments and has a checked inverse (at most 16 regressors). For draw-disjoint groups the proof uses that an expression independent of a function of itself is a.s.\ constant. Non-degeneracy propagates through the strictly increasing maps $\exp$, $\sigma$, $\tanh$ and $\Phi$.
\begin{itemize}
\item \lean{ols\_coef} is certified when $x$ and $u$ are in $L^2$ and every regressor passes (\textsc{Unc-Het}) or is drawn independently of $u$; the unique root is then $(\beta_0+\E[u],\beta)$, which covers heteroskedastic $u=h(x)\,\varepsilon$ and non-centred independent errors. Otherwise, if the expansions stay within the size limits and all second moments of $\tilde x$ and $y$ are known and rational, the checker solves the normal equations exactly. This covers endogenous errors and polynomial regressors: for $y=1+x+u$ with $u=x+e$ and independent standard normal $x$ and $e$ it certifies the slope 2 and refutes 1.
\item \lean{median\_coef} and \lean{HuberCoef} need $x\in L^1$, $u$ drawn independently of every regressor, a centre $c$ of symmetry of $u$ (as derived for \lean{Symmetric} above), and mass of $u$ near $c$, i.e.\ $\Pr(|u-c|<w)>0$ for all $w>0$. The root is then $(\beta_0+c,\beta)$: $\phi(w)=\E[\psi(u-c-w)]$ is odd and strictly negative for $w>0$, so $\E[w\,\phi(w)]<0$ for $w=\tilde x^\top d\ne0$ (the $\mathrm{sgn}(0)=0$ score agrees with median regression for continuous errors but differs at atoms such as $\mathrm{Bernoulli}(1/4)$).
\item \lean{glm\_coef} is certified for bounded affinely independent regressors. By the tower property the score is $\E[\tilde x\,w(\eta_b)(\mu(\eta^*)-\mu(\eta_b))]$, with $w\equiv1$ for the canonical links and $w=1/(1+e^\eta/\theta)$ for NB2, and strict monotonicity of $\mu$ gives uniqueness.
\end{itemize}
Each contract is refuted when its identification conditions hold and $v$ is not the true coordinate. The linear contracts are also refuted when $j>K$. All coefficient contracts are refuted when an exact linear dependence $d_0+\sum_kd_kx_k=0$ with $d\ne0$ is found, since the root is then not unique; this includes constant, repeated and shifted regressors and needs no moments. The linear contracts are refuted as well when the estimand does not exist because a moment is provably missing: a regressor or $u$ outside $L^2$ for \lean{ols\_coef}, a regressor outside $L^1$ for \lean{median\_coef} and \lean{HuberCoef}. Otherwise, out-of-range GLM coordinates return \unknown{}.

\section{Ablation of the analyses of v0.3.0}
\label{app:ablation}

Table~\ref{tab:ablation-old} removes one analysis at a time from release \lean{v0.3.0}. \emph{Draw-ID independence}: two expressions that both contain a draw may always be dependent. \emph{Enclosures}: $\sigma$ ranges over $[0,1]$ and $\exp$ over $[0,\infty)$. \emph{Holes}: conditioning expressions are not replaced by their values. \emph{Covariance witnesses} and \emph{estimand refutation} switch off the corresponding rules. The enclosures, the holes and the covariance witnesses matter mainly where our own benchmark exercises them: on the held-out designs only the holes contribute, with 4 decisions.

\begin{table}[t]
\centering
\caption{Ablation of release \lean{v0.3.0}: valid specifications certified and invalid ones refuted, and the change when one analysis is removed.}
\label{tab:ablation-old}
\footnotesize
\setlength{\tabcolsep}{4pt}
\resizebox{\linewidth}{!}{\begin{tabular}{lccccc}
\toprule
Removed analysis & Support & Moments & Structure & Estimand & All \\
\midrule
\multicolumn{6}{l}{\emph{Development benchmark}} \\
none (certified, refuted) & 16, 13 & 22, 16 & 74, 38 & 45, 36 & 157, 103 \\
draw-ID independence & 0, 0 & $-2$, $-1$ & $-16$, $-10$ & $-35$, $-19$ & $-53$, $-30$ \\
enclosures of sigmoid and exp & $-4$, 0 & 0, 0 & 0, 0 & 0, 0 & $-4$, 0 \\
conditional-independence holes & 0, 0 & 0, 0 & $-16$, $-3$ & 0, 0 & $-16$, $-3$ \\
covariance witnesses & 0, 0 & 0, 0 & $-4$, $-3$ & 0, 0 & $-4$, $-3$ \\
estimand refutation & 0, 0 & 0, $-3$ & 0, 0 & 0, $-35$ & 0, $-38$ \\
\midrule
\multicolumn{6}{l}{\emph{Held-out benchmark}} \\
none (certified, refuted) & 5, 3 & 9, 2 & 11, 1 & 13, 5 & 38, 11 \\
draw-ID independence & 0, $-2$ & $-4$, 0 & $-4$, 0 & $-2$, $-3$ & $-10$, $-5$ \\
enclosures of sigmoid and exp & 0, 0 & 0, 0 & 0, 0 & 0, 0 & 0, 0 \\
conditional-independence holes & 0, 0 & 0, 0 & $-4$, 0 & 0, 0 & $-4$, 0 \\
covariance witnesses & 0, 0 & 0, 0 & 0, 0 & 0, 0 & 0, 0 \\
estimand refutation & 0, 0 & 0, 0 & 0, 0 & 0, $-5$ & 0, $-5$ \\
\bottomrule
\end{tabular}
}
\end{table}

\section{Details of the two data generators}
\label{app:generators}

Both observations concern single options of data generators, not the estimators of these packages. We are grateful to the maintainers for publishing their generators openly, which makes this kind of check possible, and we reported both observations to them.

\paragraph{Versions.} The observations and all numbers below refer to \texttt{lifelines} 0.30.3 (released 5 March 2026) and \texttt{DoubleML} 0.11.5 (released 1 December 2026), the latest releases when we reported them on 29 December 2026 (issue 1779 of \texttt{lifelines} and issue 516 of \texttt{doubleml-for-py}). On that day the relevant code was the same in the development versions (commits \lean{7a8fc34} and \lean{ab1573f}). We found no earlier public report of either. Later versions may differ; our scripts pin the two releases.

\paragraph{A survival design.} In \texttt{lifelines}~\cite{davidsonpilon2019lifelines} 0.30.3, the Cox option of \lean{generate\_\allowbreak hazard\_\allowbreak rates} calls \lean{constant\_\allowbreak coefficients(\allowbreak d,\allowbreak{} timelines,\allowbreak{} independent)}, whose third parameter is \lean{constant}. With the default \lean{independent=0} the effects are therefore not held constant, and with \lean{independent=k} for $k>0$ they are constant but none is zero. Over 500 seeds with three covariates, some effect varies over time in 97\% of the default runs. We also simulated 1\,000 subjects per seed and tested proportional hazards at the 5\% level (Bonferroni over the covariates), skipping seeds with a non-finite effect or hazard, a negative baseline hazard or fewer than 100 events. The test rejects in 41\% of 411 datasets as released and in 6\% of 422 with the argument passed by name. Under proportional hazards, the change of the log hazard between two times does not depend on the covariates. For the effects of one seed, rounded to three decimals, the checker refutes this contract for $t=2$ and $t=8$, and refutes for \lean{independent=2} that any covariate is independent of the covariate part of the log hazard. With the argument passed by name, it certifies the first contract, and the second for exactly two of the three covariates.

\paragraph{A regression design.} In \texttt{DoubleML}~\cite{bach2022doubleml} 0.11.5, \lean{make\_\allowbreak lplr\_\allowbreak LZZ2020} simulates $\Pr(Y=1\mid D,X)=\sigma(\alpha D+r_0(X))$. Its default continuous treatment is $D=a_0(X)$, as its documentation states. Then for every $\alpha'$ the pair $(\alpha',\,r_0+(\alpha-\alpha')a_0)$ gives the same law of $(X,D,Y)$, so $\alpha$ is not identified when $r_0$ is unknown. The arXiv version of~\cite{liu2021lplr} draws $D\mid X\sim\mathcal{N}(a_0(X),1)$; the accepted version adds that the noise is truncated to $(-2,2)$. \dgptype{} certifies \lean{CondIndep([D],[D],X)}, which holds exactly when $D$ is a.s.\ a function of $X$, for the default treatment and refutes it with the untruncated and with the truncated noise. The encoding replaces $\pi$ by $355/113$. As an illustration, we ran the package's estimator with additive splines on 200 datasets with $n=2\,000$ and $\alpha=0.5$. The nominal 95\% intervals cover 0.5 in 95.5\% of the default datasets and in 96.5\% with the untruncated noise, but the standard deviation of the estimates is 1.09 against 0.06. The binary treatments of the generator are drawn at random and are not affected.

\end{document}